\documentclass{SciPost}
\usepackage{fix-cm}
\usepackage{amsmath}
\usepackage{amsthm}
\usepackage{mathtools}
\usepackage{multirow}
\usepackage{bm}
\usepackage{bbm}
\usepackage{graphicx}
\usepackage{tikz}
\usepackage{scalerel}
\usepackage{braket}
\usepackage{mathrsfs}
\usepackage{enumerate}
\usepackage{todonotes}
\usepackage{svg}
\usepackage{lipsum}
\usepackage{multirow}
\usepackage{cleveref}
\usepackage{array}

\hypersetup{
    colorlinks,
    linkcolor={red!50!black},
    citecolor={blue!50!black},
    urlcolor={blue!80!black}
}

\usepackage[bitstream-charter]{mathdesign}
\DeclareSymbolFont{usualmathcal}{OMS}{cmsy}{m}{n}
\DeclareSymbolFontAlphabet{\mathcal}{usualmathcal}

\fancypagestyle{SPstyle}{
\fancyhf{}
\lhead{\colorbox{scipostblue}{\bf \color{white} ~SciPost Physics }}
\rhead{{\bf \color{scipostdeepblue} ~Submission }}

\fancyfoot[C]{\textbf{\thepage}}
}

\definecolor{TomGreen}{HTML}{2e8b57}

\newtheorem{example}{Example}

\renewcommand{\vec}{\boldsymbol}
\newcommand{\tr}{\mathrm{tr}}
\newcommand{\ketbra}[2]{\ket{#1}\!\bra{#2}}

\begin{document}

\pagestyle{SPstyle}

\begin{center}{\Large \textbf{\color{scipostdeepblue}{
    Integrability of the Floquet-PXP model\\
}}}\end{center}

\begin{center}\textbf{Thomas M.\ Edge\textsuperscript{$\star$} and Katja Klobas\textsuperscript{$\dagger$}}\end{center}

\begin{center}
School of Physics and Astronomy, University of Birmingham, Birmingham, United Kingdom
\\[\baselineskip]
$\star$ \href{mailto:tme813@student.bham.ac.uk}{\small tme813@student.bham.ac.uk}\,,\quad
$\dagger$ \href{mailto:k.klobas@bham.ac.uk}{\small k.klobas@bham.ac.uk}
\end{center}

\section*{\color{scipostdeepblue}{Abstract}}
\textbf{\boldmath{%
  We consider the deterministic Floquet-PXP model, also known as `Rule 201'. In the Rydberg-constrained sector the model cyclically flips between three vacuum states, and domain walls between these states behave as interacting quasiparticles with integrable pairwise scattering. However, besides this observation, the integrability of the model has not been further explored. In this paper, we show that the model can be diagonalised with coordinate Bethe ansatz. We first introduce a perturbation, which induces the dispersion of quasiparticles and preserves the integrability. We then construct Bethe states for the perturbed model, which proves that the deterministic Floquet-PXP model is indeed integrable. Finally, we obtain the thermodynamic-Bethe-ansatz equations, which enables the hydrodynamic treatment of the model.
}}

\vspace{\baselineskip}

\noindent\textcolor{white!90!black}{%
\fbox{\parbox{0.975\linewidth}{%
\textcolor{white!40!black}{\begin{tabular}{lr}%
  \begin{minipage}{0.6\textwidth}%
    {\small Copyright attribution to authors. \newline
    This work is a submission to SciPost Physics. \newline
    License information to appear upon publication. \newline
    Publication information to appear upon publication.}
  \end{minipage} & \begin{minipage}{0.4\textwidth}
    {\small Received Date \newline Accepted Date \newline Published Date}%
  \end{minipage}
\end{tabular}}
}}
}


\vspace{10pt}
\noindent\rule{\textwidth}{1pt}
\tableofcontents
\noindent\rule{\textwidth}{1pt}
\vspace{10pt}

\section{Introduction}\label{sec:intro}
Quantum integrable models offer an unprecedented insight into the behaviour of quantum systems of many particles. They are typically divided into non-interacting fermionic (or bosonic) systems, whose properties can be completely determined by solving a single-particle problem, and interacting integrable models with non-trivial many-body couplings. The latter, while undoubtedly physically richer~\cite{bonnes2014lightcone,spohn2018interacting}, 
are also typically harder to study \emph{ab initio}, both analytically~\cite{lieb1961two} and numerically~\cite{surace2022fermionic}. However, the zoology of quantum integrability is richer than the non-interacting/interacting dichotomy. In recent years, there has been a renewed interest in models that possess some of the features of interacting dynamics, but their particularly simple form of interactions allows for analytical tractability going beyond Bethe ansatz~\cite{bethe1931theorie,faddeev1996algebraic,takahashi1999thermodynamics}. Examples include so-called ``free fermions in disguise''~\cite{fendley2019free,alcaraz2020integrable,fendley2024free,vona2025exact,fukai2025quantum,vernier2026hilbert,szaszschagrin2026construction,szaszschagrin2026correlation,zheng2026exact}, strong-interaction limits of standard integrable models~\cite{denardis2014analytical,pozsgay2014quantum,pozsgay2016real,piroli2017exact,bertini2017quantum,yang2020hilbert,zadnik2021folded1,zadnik2021folded2,pozsgay2021integrable,tartaglia2022realtime}, and certain integrable cellular automata~\cite{medenjak2017diffusion,medenjak2019twospecies,friedman2019integrable,buca2021rule,klobas2021exact,gombor2022superintegrable,gombor2024integrable,krajnik2022exact}.

Here we consider one model from this family, the Floquet-PXP cellular automaton, known also as ``Rule 201'', introduced in Refs.~\cite{wilkinson2020exact,iadecola2020nonergodic}. The model is a fine-tuned Trotterised version~\cite{giudici2024unravelling,white2026quantum,cesa2026engineering} of the PXP model~\cite{sachdev2002mott,fendley2004competing,lesanovsky2011many}, which is a paradigmatic example of a system supporting quantum many-body scars~\cite{bernien2017probing,turner2018weak,moudgalya2022quantum}. Precisely as the PXP model, the Floquet-PXP automaton also exhibits Hilbert-space fragmentation: two excited neighbouring sites stay frozen, and therefore the sectors with different configurations of excited neighbours are dynamically disconnected. However, the largest sector --- the one without neighbouring excitations --- is still exponentially large in the system size, and is the sector of experimental interest that shows scarred behaviour in the Hamiltonian limit~\cite{bernien2017probing,giudici2024unravelling}. Ref.~\cite{wilkinson2020exact} has shown that in this sector, the Floquet-PXP automaton maps between three distinct low-entropy configurations, referred to as ``vacua''. A domain wall between two vacua behaves as a stable quasiparticle: it moves with a fixed-velocity $\pm\frac{1}{3}$ and after encountering an oppositely moving quasiparticle it shifts further ahead compared to its previous trajectory, before continuing in the same direction. Since the quasiparticles are stable and undergo non-trivial pairwise interactions, Ref.~\cite{wilkinson2020exact} suggested the model is integrable, but has not provided its Bethe-ansatz description.

In this paper we address the question of integrability of Rule 201. Our aim is to diagonalise its time-evolution operator by expressing the eigenstates with Bethe ansatz, i.e.\ we reduce the eigenstate amplitudes into products of two-body scattering contributions. This is a-priori a non-trivial task, as the particles moving in the same direction never interact with each other under the dynamics, and therefore it is not possible to directly determine their scattering amplitude. We solve this problem by employing the ideas of Refs.~\cite{friedman2019integrable,gombor2024integrable}, which resolved an analogous issue in the case of the cellular automaton referred to as ``Rule 54''~\cite{buca2021rule}: its time-evolution operator $U_{54}$ also generates the dynamics with dispersionless interacting ballistic quasiparticles. Ref.~\cite{friedman2019integrable} proposed to add a non-trivial dispersion by deforming the time-evolution operator to
\begin{equation}
  U_{54}(\omega)=\mathrm{e}^{-i \omega Q_{54}} U_{54},
\end{equation}
where the Hermitian perturbation operator $Q_{54}$ commutes with the time-evolution operator, 
and the deformed operator is still integrable. This allowed the authors to diagonalise $U_{54}(\omega)$  through coordinate Bethe ansatz, and obtain the Bethe equations for the undeformed model upon taking the limit $\omega\to 0$. The construction was further formalised in Ref.~\cite{gombor2024integrable}, where it was shown that the perturbation can be lifted to a one-parameter family $Q_{54}(\Delta)$ with $Q_{54}(0)=Q_{54}$ and $[Q_{54}(\Delta),Q_{54}(\Delta^{\prime})]\neq 0$ for $\Delta \neq \Delta^{\prime}$, while still obeying $[Q_{54}(\Delta),U_{54}]=0$ and preserving integrability of the deformed time-evolution operator. This then allowed for the formulation of the details of Yang-Baxter integrability of the model, and show that the model lies on the intersection of a family of distinct integrable models. We employ an analogous strategy for Rule 201: we deform the time-evolution operator with a dispersive perturbation, and then use Bethe ansatz to diagonalise the deformed time-evolution operator, which also proves that the deformed model is integrable. Bethe equations for the original --- unperturbed --- model, are obtained in the limit of the vanishing perturbation strength.

The rest of the paper is organised as follows. In Section~\ref{sec:model} we define the model, and discuss its dynamics in the largest sector, which can be equivalently formulated in terms of the movement of quasiparticles. In Section~\ref{sec:perturbation} we present the Hermitian perturbation operator that preserves quasiparticles and adds dispersion to the model. In Section~\ref{sec:betheansatz} we diagonalise the deformed time-evolution operator and find an exact expression for its eigenvectors in terms of Bethe ansatz. In Section~\ref{sec:TBA} we discuss the thermodynamic properties of the model, and finally in Section~\ref{sec:conclusions} we finish with some closing remarks. Several of the technical details are relegated to the appendices.

\section{Model}\label{sec:model}
We consider a periodic spin-$1/2$ chain of even length $2L$, with each site indexed by a half-integer $i \in \{0,1/2,1,3/2,\ldots, L-1, L-1/2\}$, and basis states are labelled with binary configurations $\vec{s}=(s_0 s_{\frac{1}{2}} \cdots s_{L-\frac{1}{2}})$
\begin{equation}
  \ket{s_0s_{\frac{1}{2}}\cdots s_{L-\frac{1}{2}}}=
  \ket{s_0}\otimes \ket{s_{\frac{1}{2}}}\otimes \cdots \otimes \ket{s_{L-\frac{1}{2}}}.
\end{equation}
The Rule 201 dynamics are defined by applying two distinct time-evolution operators~\cite{wilkinson2020exact},
\begin{equation}
  \ket{\psi(t+\frac{1}{2})} = \begin{cases}
    {U}^{\mathrm{o}}\ket{\psi(t)}, & t \equiv 0 \pmod{1}, \\
    {U}^{\mathrm{e}}\ket{\psi(t)}, & t \equiv \frac{1}{2} \pmod{1},
  \end{cases}
\end{equation}
with $\ket{\psi(t)} \in \left({\mathbb{C}}^{2}\right)^{\otimes 2L}$. Here $U^{\rm o/e}$ are the \emph{odd} and \emph{even} time-evolution operators, which consist of a simultaneous update of odd and even sites of the chain
\begin{equation}
  {U}^{\mathrm{o}}
  =\prod\limits_{j\in\mathbb{Z}_L} V_{j+\frac{1}{2},j+1,j+\frac{3}{2}},\qquad
  {U}^{\mathrm{e}} = \prod\limits_{j\in\mathbb{Z}_L}
  V_{j,j+\frac{1}{2},j+1},
\end{equation}
where $V_{j-\frac{1}{2}, j, j+\frac{1}{2}}$ acts as an $8\times 8$ matrix on the triplet of sites
centred around $j$
\begin{equation}
V_{j-\frac{1}{2}, j, j+\frac{1}{2}} = 
  \mathbb{1}^{\otimes (2j-1)} \otimes V \otimes \mathbb{1}^{\otimes (2L-2j-2)}
\end{equation}
and $V$ is an $8 \times 8$ matrix that leaves the left and right sites intact while acting non-trivially on the central qubit through a deterministic rule $\chi: \mathbb{Z}_2^{\times 3} \rightarrow \mathbb{Z}_2$
\begin{equation}
  V=\delta_{s_1',s_1}\delta_{s_2',\chi(s_1,s_2,s_3)}\delta_{s_3',s_3},\qquad
  \chi(s_{j-1/2}, s_{j}, s_{j+1/2}) =
  \begin{cases}
    1-s_j,\quad& s_{j-1/2}=s_{j+1/2}=0,\\
    s_j,&\text{otherwise}.
  \end{cases}
\end{equation}
In words, the update rule implements a deterministic \emph{kinetic constraint} that makes the middle site flip only if both its neighbours are $0$. We refer to the application of both half-time steps as one \emph{full} time step, and denote the corresponding time-evolution operator by 
\begin{equation}
  {U}={U}^\mathrm{e} {U}^\mathrm{o}.
\end{equation}

\begin{figure}
\centering
\begin{tikzpicture}
\node[anchor=south west,inner sep=0] (img) at (0,0) {\includegraphics[width=0.8\textwidth]{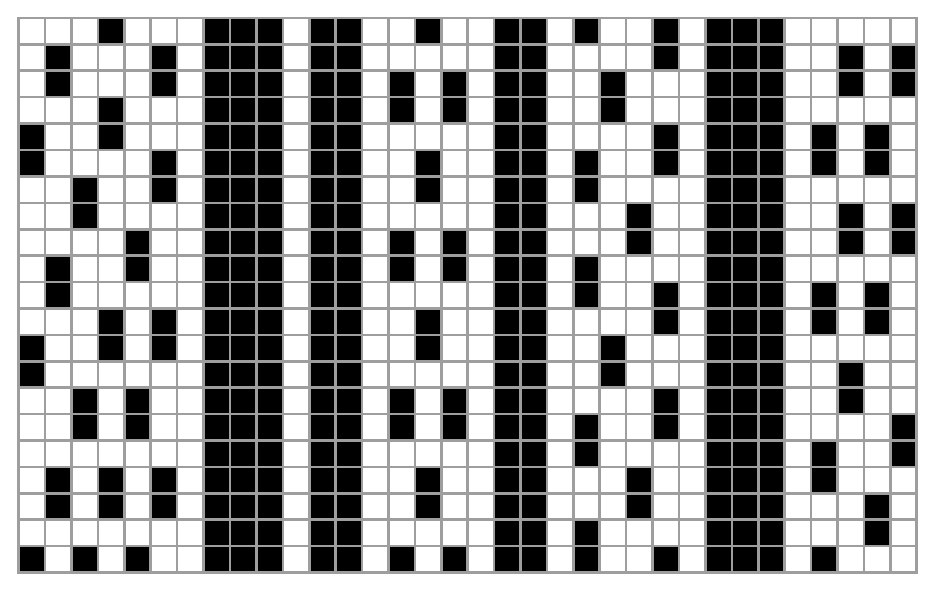}};
\draw[-stealth, thick] ([xshift=-1.2cm, yshift=-0.2cm]img.south) -- node[below] {$x$} ++(2.5, 0);
\draw[-stealth, thick] ([xshift=-0.2cm, yshift=-1.2cm]img.west) -- node[left] {$t$} ++(0, 2.5);
\end{tikzpicture}
\caption{Evolution of arbitrary initial state under 201 evolution. Black squares represent $1$ in some configuration while white squares represent $0$. Notice when there are $2$ (or more) black squares next to each other these are invariant under time evolution. Configurations are shown at half-time steps (i.e. every other row is a full time step).}
\label{fig:randomConfig}
\end{figure}

The dynamics give rise to localised conservation laws: any adjacent pair of ones i.e.\ $s_j=s_{j+\frac{1}{2}}\allowbreak=1$ is invariant under time evolution (see Fig.~\ref{fig:randomConfig}). Consequently, the model exhibits Hilbert space fragmentation~\cite{moudgalya2022quantum} as the full Hilbert space is partitioned into dynamically disconnected sectors defined by the numbers and positions of localised excitations. Here we consider the largest sector, denoted by $\mathcal{H}_P$, which is the sector obeying the Rydberg constraint~\cite{lesanovsky2011many}, namely it is spanned by the set of basis states corresponding to configurations containing no adjacent pairs of ones.

To this end we introduce the projection operator $P$, which acts trivially on states from $\mathcal{H}_P$ and projects to $0$ any state that contains a pair of neighbouring $1$'s
\begin{equation}
    P = \prod\limits_{j=0}^{2L-1} \left(\mathbb{1}-\ketbra{11}{11}_{j/2}\right),
\end{equation}
where we use the notation
\begin{equation}
    \ketbra{s_1 s_2 \ldots s_r}{b_1 b_2 \ldots b_r}_j 
    =\prod\limits_{l=0}^{r-1} \ketbra{s_{l+1}}{b_{l+1}}_{j+l/2},
\end{equation}
with
\begin{equation}
    \ketbra{s}{b}_j = \mathbb{1}^{\otimes 2j} \otimes \ketbra{s}{b} \otimes \mathbb{1}^{\left(\otimes 2L-2j-1\right)},\qquad
    \ketbra{s}{b} =
    \begin{bmatrix}
        \delta_{s,0} \delta_{b,0}  & \delta_{s,0} \delta_{b,1} \\
        \delta_{s,1} \delta_{b,0} & \delta_{s,1} \delta_{b,1}
    \end{bmatrix}.
\end{equation}
We also implicitly use periodic boundary conditions, i.e.\
\begin{equation}
  \ketbra{s_{L+j}}{b_{L+j}}\equiv \ketbra{s_{j}}{b_{j}}.
\end{equation}

\subsection{Quasiparticle dynamics}
\begin{figure}
\centering
\begin{tikzpicture}
    \node[anchor=south west,inner sep=0] (img) at (0,0) {\includegraphics[width=0.4\textwidth]{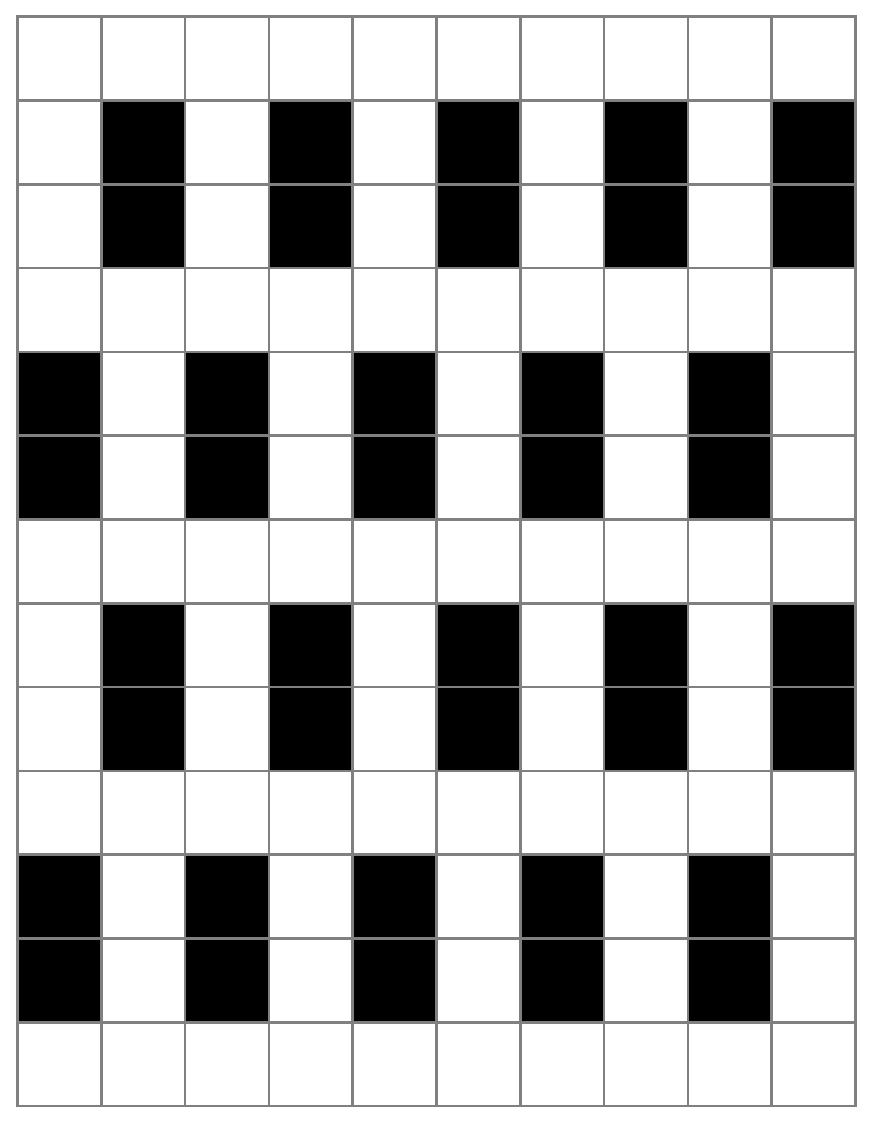}};

    \draw[-stealth, thick] ([xshift=-1.2cm, yshift=-1.0cm]img.south) -- node[below] {$x$} ++(2.5, 0);
    \draw[-stealth, thick] ([xshift=-1.0cm, yshift=-1.2cm]img.west) -- node[left] {$t$} ++(0, 2.5);

    \path (img.south east) -- (img.north east)
        coordinate[pos=0.05] (row0)
        coordinate[pos=0.2] (row1)
        coordinate[pos=0.35] (row2)
        coordinate[pos=0.5] (row3)
        coordinate[pos=0.65] (row4)
        coordinate[pos=0.8] (row5)
        coordinate[pos=0.95] (row6);
 
    \path (img.south west) -- (img.north west)
        coordinate[pos=0.05] (Lrow0)
        coordinate[pos=0.2] (Lrow1)
        coordinate[pos=0.35] (Lrow2)
        coordinate[pos=0.5] (Lrow3)
        coordinate[pos=0.65] (Lrow4)
        coordinate[pos=0.8] (Lrow5)
        coordinate[pos=0.95] (Lrow6);
        
    \node[gray, inner sep=5pt, anchor=east] at ([xshift=-0.1cm]Lrow0) {$0$};
    \node[gray, inner sep=5pt, anchor=east] at ([xshift=-0.1cm]Lrow1) {$1$};
    \node[gray, inner sep=5pt, anchor=east] at ([xshift=-0.1cm]Lrow2) {$2$};
    \node[gray, inner sep=5pt, anchor=east] at ([xshift=-0.1cm]Lrow3) {$3$};
    \node[gray, inner sep=5pt, anchor=east] at ([xshift=-0.1cm]Lrow4) {$4$};
    \node[gray, inner sep=5pt, anchor=east] at ([xshift=-0.1cm]Lrow5) {$5$};
    \node[gray, inner sep=5pt, anchor=east] at ([xshift=-0.1cm]Lrow6) {$6$};

    \node[anchor=west] (ket0) at (row0) {$\ket{0000000000}$};
    \node[anchor=west] (ket1) at (row1) {$\ket{1010101010}$};
    \node[anchor=west] (ket2) at (row2) {$\ket{0101010101}$};
    \node[anchor=west] (ket3) at (row3) {$\ket{0000000000}$};
    \node[anchor=west] (ket4) at (row4) {$\ket{1010101010}$};
    \node[anchor=west] (ket5) at (row5) {$\ket{0101010101}$};
    \node[anchor=west] (ket6) at (row6) {$\ket{0000000000}$};
    
    \path (ket0) -- (ket1) node[midway] {$\uparrow$};
    \path (ket1) -- (ket2) node[midway] {$\uparrow$};
    \path (ket2) -- (ket3) node[midway] {$\uparrow$};
    \path (ket3) -- (ket4) node[midway] {$\uparrow$};
    \path (ket4) -- (ket5) node[midway] {$\uparrow$};
    \path (ket5) -- (ket6) node[midway] {$\uparrow$};
    
\path (img.south west) -- (img.south east)
    coordinate[pos=0.07] (col0)
    coordinate[pos=0.27] (col1)
    coordinate[pos=0.46] (col2)
    coordinate[pos=0.65] (col3)
    coordinate[pos=0.84] (col4);

\node[gray, inner sep=5pt, anchor=north] at ([yshift=-0.1cm]col0) {$0$};
\node[gray, inner sep=5pt, anchor=north] at ([yshift=-0.1cm]col1) {$1$};
\node[gray, inner sep=5pt, anchor=north] at ([yshift=-0.1cm]col2) {$2$};
\node[gray, inner sep=5pt, anchor=north] at ([yshift=-0.1cm]col3) {$3$};
\node[gray, inner sep=5pt, anchor=north] at ([yshift=-0.1cm]col4) {$4$};    
\end{tikzpicture}
\vspace{0cm} 
\caption{Evolution of vacuum configuration. The chequerboard is a pictorial representation of the evolution. The $x$-axis represents sites and the $y$-axis represents time steps, with each row representing a half-time step. The grey numbers to the left represent full-time steps, with the kets on the right representing the binary configuration of the chain at these full time steps. Specifically, the evolving kets on the r.h.s.\ that repeats every 3 full-time steps represents the so-called vacuum orbit.
\label{fig:vacuumevolution}}
\end{figure}

As was observed in Ref.~\cite{wilkinson2020exact}, the system admits three vacuum configurations which are mapped into each other: all $0$s, a repeating pattern of $10$ starting on an integer indexed site, and a pattern of $01$ starting on a half-integer indexed site. These three vacua compose a unique trajectory, the so called \emph{vacuum trajectory}, which we show in Fig.~\ref{fig:vacuumevolution}. 

\begin{figure}
    \centering
    \includegraphics[width=0.5\linewidth]{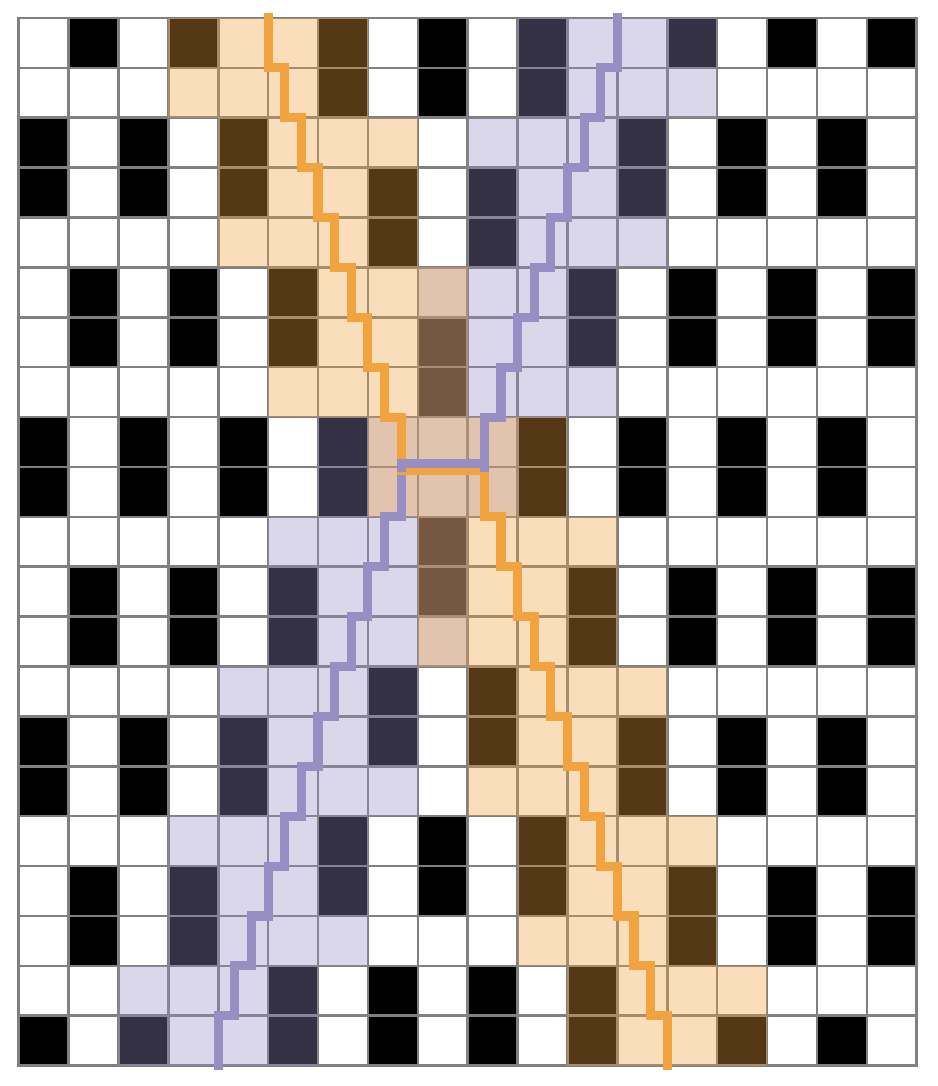}
    \caption{Interacting quasiparticles. The purple represents a $\nu = +$ quasiparticle while the orange line represents a $\nu=-$ particle. The shaded squares around each line indicate the 4-site extent used to detect quasiparticles as in the first 4 columns of Table~\ref{tab:qpdetection}. The solid lines represent the exact fractional position of the quasiparticles as in the final column of Table~\ref{tab:qpdetection}.  \label{fig:QPinteraction}}
\end{figure}

Inside the reduced sector $\mathcal{H}_P$, the dynamics can be understood as quasiparticle excitations on top of the vacuum trajectory. In particular, a domain wall between two distinct vacuum patterns can be understood as a left or right-moving quasiparticle that moves ballistically with an effective velocity $\pm\frac{1}{3}$ and interacts non-trivially with other quasiparticles. When two oppositely-moving quasiparticles meet, they undergo scattering, after which both of their trajectories get displaced for $\tfrac{2}{3}$ in the direction of their travel, as shown in Fig.~\ref{fig:QPinteraction}.
We refer to the two different species of quasiparticles as left-movers and right-movers, and we label their \emph{quasiparticle type} by $\nu=-$ and $\nu=+$ respectively~\footnote{Note that the quasiparticle interpretation extends to the full Hilbert space, where the static pairs of ones act as reflective boundaries for the quasiparticles~\cite{wilkinson2020exact}. The dynamics still preserves the total number of quasiparticles, but the numbers of left and right-movers are not separately conserved.}.

As the quasiparticles are domain walls between different vacuum configurations, their presence in a given configuration can be observed by the existence of one of the following three subconfigurations
\begin{equation}
  (0001),\qquad (1000),\quad \text{or}\quad (1001),
\end{equation}
and their type is determined by the parity of the sites on which they appear, which we summarise in Table~\ref{tab:qpdetection} (see Ref.~\cite{wilkinson2020exact} for details). Note that as the configuration is extended on $4$ sites, the exact position of the quasiparticle is somewhat arbitrary, and for convenience we choose to label it with fractional positions
\begin{equation}
  x^{\nu}=j+\delta^{\nu}, \quad j\in\mathbb{Z}_{L},\qquad
  \delta^{-}\in\left\{0,\frac{1}{3},\frac{2}{3}\right\},\quad
  \delta^{+}\in\left\{\frac{1}{6},\frac{1}{2},\frac{5}{6}\right\},
\end{equation}
as shown in the last columns of Table~\ref{tab:qpdetection}. We stress that this choice works only for integer times, and it can be extended to \emph{half-integer} time steps by swapping $+\leftrightarrow -$.
\begin{table}
  \centering
  \begin{tabular}{c c c c || c c}
    \hline
    $j-1$ & $j-\frac{1}{2}$ & $j$ & $j+\frac{1}{2}$ & $\nu$ & $x$ \\
    \hline
    0 & 0 & 0 & 1 & $-$ & $j \phantom{-\frac{1}{3}}$ \\
    1 & 0 & 0 & 0 & $-$ & $j-\frac{1}{3}$ \\
    1 & 0 & 0 & 1 & $+$ & $j-\frac{1}{6}$ \\
    \hline
  \end{tabular}
  \quad
  \begin{tabular}{c c c c || c c}
    \hline
    $j-\frac{1}{2}$ & $j$ & $j+\frac{1}{2}$ & $j+1$ & $\nu$ & $x$ \\
    \hline
    0 & 0 & 0 & 1 & $+$ & $j+\frac{1}{2}$ \\
    1 & 0 & 0 & 0 & $+$ & $j+\frac{1}{6}$ \\
    1 & 0 & 0 & 1 & $-$ & $j+\frac{1}{3}$ \\
    \hline
  \end{tabular}
  \caption{Mapping between quasiparticle positions and configurations on the
  lattice. Here we assume $j\in\mathbb{Z}$, and $\nu$ refers to the
  quasiparticle type; $+$ and $-$ denote right and left movers respectively.
  \label{tab:qpdetection}}
\end{table}

In the $\mathcal{H}_P$ sector, each basis state corresponds to a unique quasiparticle configuration, and therefore we can equivalently label it in terms of quasiparticle positions. We will interchangeably use
\begin{equation}\label{eq:basis1}
  \ket{\vec{x},\vec{\nu}}
  =\ket{x_1,x_2,\ldots,x_{N^{+}+N^{-}};\nu_1,\nu_2,\ldots,\nu_{N^{+}+N^{-}}},
\end{equation}
and
\begin{equation}\label{eq:basis2}
  \ket{\vec{x}^{-},\vec{x}^+}=
  \ket{x_1^{-},\ldots,x_{N^-}^{-}; x_1^{+},\ldots, x_{N^+}^{+}}.
\end{equation}
Here $N^{-}$ and $N^{+}$ are numbers of left and right movers in the configuration, $N=N^{+}+N^{-}$ is the total number of quasiparticles, $\vec{x}$ are the \emph{ordered} positions of \emph{all} the particles in a given configuration, $\vec{\nu}$ are their corresponding types, and $\vec{x}^{\nu}$ are the ordered positions of particles of type $\nu$. 

With a direct inspection of the definitions of quasiparticle positions (cf.\ Table~\ref{tab:qpdetection}) we can convince ourselves that the positions and types of neighbouring quasiparticles need to fulfil the following set of constraints 
\begin{equation}\label{eq:neighbourConstraints}
  \begin{tabular}{c|| c | c }
    \hline
    types & minimal distance 
    & fractional positions \\ \hline
    $\nu_j=\nu_{j+1}$ & $x_{j+1}-x_j \geq \frac{4}{3}$ & 
    $x_{j+1}\equiv \frac{1}{3} + x_{j}\pmod{1}$\\
    $\nu_j\neq \nu_{j+1}$ & $x_{j+1}-x_j \geq \frac{5}{6}$ & 
    $x_{j+1}\equiv \frac{1}{6}- x_j \pmod{1}$\\
    \hline
  \end{tabular}.
\end{equation}
Note that since we are working on a periodic chain and we need two vacua to form a quasiparticle, the minimal non-trivial number of quasiparticles in a given configuration is necessarily $2$. In fact, from Ref.~\cite{wilkinson2020exact} we have the constraint on the number of particles in a configuration as
\begin{equation}\label{eq:qpconstraint}
    N^+-N^- \equiv 0 \pmod{3}.
\end{equation}
Here we introduce the set $\mathcal{D}_{N^{-},N^{+}}$ as the set of all possible quasiparticle configurations given a set number of left- and right-movers
\begin{equation}\label{eq:setOfStates}
\begin{aligned}
  \mathcal{D}_{N^{-},N^{+}}&=\Big\{(\vec{x},\vec{\nu})=(x_1,x_2,\ldots,x_{N};\nu_1,\nu_2,\ldots,\nu_N) \big| \quad \\
  &N=N^{-}+N^{+},\ m^{-}(\vec{\nu})=N^{-},\ m^{+}(\vec{\nu})=N^{+},\\
  &\forall j: \nu_j\in\{+,-\},\ x_j=z_j+\delta^{\nu_j}_j,\ z_j\in\mathbb{Z}_L,\ 
  \delta^{-}_j\in\left\{0,\frac{1}{3},\frac{2}{3}\right\},\
  \delta^{+}_j\in\left\{\frac{1}{6},\frac{1}{2},\frac{5}{6}\right\},\\
  &\text{and } 
  (x_j,x_{j+1},\nu_j,\nu_{j+1})\text{ satisfy Eq.~\eqref{eq:neighbourConstraints}},
  \Big\}
\end{aligned}
\end{equation}
where $m^{+/-}(\vec{\nu})$ is the multiplicity of $+/-$ in the string $\vec{\nu}$. As was shown in Ref.~\cite{wilkinson2020exact} the cardinality of $\mathcal{D}_{N^-,N^+}$ for a given $L$ is given by
\begin{equation}
  \lvert \mathcal{D}_{N^-,N^+} \rvert = \frac{L(3L-2N^{+}-2N^{-})}{\ell^-\ell^+}\binom{\ell^-}{N^-}\binom{\ell^+}{N^+}, \qquad \ell^{\pm} = L-\frac{N^{\pm}+2N^{\mp}}{3}.
\end{equation}

We finish this discussion with an example.
\begin{example}
Consider the configuration
\begin{equation}
    (0101001001010001).
\end{equation}
Using the quasiparticle identification given above, this configuration contains four quasiparticles:
\begin{enumerate}
    \item A left-moving $(1001)$ quasiparticle with $j=2$. From the corresponding entry in table \ref{tab:qpdetection}, its position is
    \begin{equation}
        x^- = j+\frac{1}{3}=2\frac{1}{3}.
    \end{equation}
    \item A right-moving $(1001)$ quasiparticle with $j=4$, with position
    \begin{equation}
        x^+ = j-\frac{1}{6}=3\frac{5}{6}.
    \end{equation}
    \item A right-moving $(1000)$ quasiparticle with $j=6$, with position
    \begin{equation}
        x^+ = j+\frac{1}{6}=6\frac{1}{6}.
    \end{equation}
    \item A left-moving $(0001)$ quasiparticle with $j=7$, with position
    \begin{equation}
        x^- = j=7.
    \end{equation}
\end{enumerate}
Thus the binary configuration is represented by
\begin{equation}
    \ket{2\frac{1}{3},3\frac{5}{6},6\frac{1}{6},7;-++-}\equiv\ket{2\frac{1}{3},7;3\frac{5}{6},6\frac{1}{6}}.
\end{equation}
\end{example}

\section{Dispersive perturbation}\label{sec:perturbation}
As the quasiparticles of the same type never scatter with each other, it is hard to determine the appropriate scattering amplitudes of Bethe ansatz directly, therefore we follow the approach of Refs.~\cite{friedman2019integrable,gombor2024integrable}, and aim to find a dispersive perturbation of the model,
\begin{equation}\label{eq:fullop}
  {U}(\omega)=\mathrm{e}^{-i \omega {Q}}{U},\qquad U(0)\equiv U,
\end{equation}
with a Hermitian operator $Q$ that commutes with $U$ in the sector $\mathcal{H}_P$,
\begin{equation}\label{eq:UQcommutator}
  [Q,U]P=0,
\end{equation}
and preserves the integrability of the model.  

The perturbation ${Q}$ is constructed such that we generate the necessary dispersion but also separately conserve quasiparticle numbers; details of the procedure to construct $Q$ and details on showing Eq.~\eqref{eq:UQcommutator} can be found in Appendix~\ref{app:constructingQ}. We define
\begin{equation}\label{eq:Hamiltonian}
  Q = Q^{(R)}+Q^{(L)},\qquad
  Q^{(R/L)}=\sum_{2s\in \mathbb{Z}_{2L}} q_s^{(R/L)},
\end{equation}
where we split the operator $Q$ into $Q^{(L)}$ and $Q^{(R)}$ by imposing $Q^{(L)}=Q^{(R) \dagger}$. The local terms $q_s^{(R/L)}$ are expressed in terms of the following local operators
\begin{equation}\label{eq:defQs}
  \begin{aligned}
    q_s^{(1)}&=\ketbra{000001}{000101}_s, &
    q_s^{(2)}&=\ketbra{101000}{100000}_s, \\
    q_s^{(3)}&=\ketbra{101001}{100101}_s, &
    q_s^{(4)}&=\ketbra{1001001}{1000101}_s, \\
    q_s^{(5)}&=\ketbra{1010001}{1001001}_s, &  
    q_s^{(6)}&=\ketbra{00001000}{00010000}_s, & \\
    q_s^{(7)}&=\ketbra{10010001}{10001001}_s,
  \end{aligned}
\end{equation}
as
\begin{equation}\label{eq:localqs}
  \begin{aligned}
    q_s^{(R)} &= q_{s-1}^{(1)}+q_{s-1}^{(2)}+q_{s-1}^{(3)}+q_{s-1}^{(4)}
    +q_{s-1}^{(5)}+q_{s-1}^{(6)}+q_{s-1}^{(7)}, \\
    q_s^{(L)} &= q_{s-2}^{(1)\dagger}+q_{s-3/2}^{(2)\dagger}+q_{s-3/2}^{(3)\dagger}
    +q_{s-2}^{(4)\dagger}+q_{s-5/2}^{(5)\dagger}+q_{s-5/2}^{(6)\dagger}+q_{s-3}^{(7)\dagger}.
  \end{aligned}
\end{equation}
We note that at this point the precise way to split $Q$ into $Q^{(L)}$, $Q^{(R)}$ and then into local terms is arbitrary and does not influence the final result. As we show below, the above choice is made to simplify the expressions for the action of local terms $q_s^{(R/L)}$ on the basis states $\ket{\vec{x},\vec{\nu}}$.

\subsection{Action of \texorpdfstring{$Q^{(R)}$}{Q R} on quasiparticle coordinates}\label{sec:qsR}
Comparing the form of the operator $Q^{(R)}$ with the quasiparticle definitions in Table~\ref{tab:qpdetection} we can convince ourselves that, broadly speaking, $Q^{(R)}$ moves both left and right movers to the right by one site. More concretely, using the above definition of local terms is such that for any $s\in\mathbb{Z}_{2L}/2$ the local operator acts on $\ket{\vec{x},\vec{\nu}}$ non-trivially only if one of the particles in the configuration $(\vec{x},\vec{\nu})$, say $j$-th, is located at the position
\begin{equation}
  x_j\in\Big\{s,s-\frac{1}{3},s-\frac{1}{6}\Big\},
\end{equation}
otherwise we have
\begin{equation}
  q_s^{(R)} \ket{\vec{x},\vec{\nu}} = 0.
\end{equation}
Assuming now that we are in the former case, i.e.\ $s=\frac{1}{2}\lceil 2x_j\rceil$, the $j$-th particle will under $q_s^{(R)}$ move to the right as $x_j\to x_{j}+1$ (i.e.\ the process described by one of the $q_s^{(1/2/3)}$) if the resulting configuration is allowed by the constraints on quasiparticle positions (cf.\ Eq.~\eqref{eq:neighbourConstraints}). In the opposite case the basis state is either annihilated, or an alternative process (given by one of the $q_s^{(4/5/6/7)}$) happens, which also changes the positions of its neighbours. We can summarise these processes by 
\begin{equation}\label{eq:defThetaJ}
  q_{\lceil 2x_j\rceil/2}^{(R)} \ket{\vec{x},\vec{\nu}} = 
  \theta_j^{(R)}(\vec{x},\vec{\nu})\ket{\phi_j^{(R)}(\vec{x},\vec{\nu})},
\end{equation}
where $\theta_j^{(R)}(\vec{x},\vec{\nu})\in\{0,1\}$ encodes the \emph{local} conditions under which the operator acts non-trivially on the state,
\begin{equation}\label{eq:thetaJExplicit}
  \theta_j^{(R)}(\vec{x},\vec{\nu})=
  \begin{cases}
    0, & \nu_j=\nu_{j+1} \text{ and } x_{j+1}=x_j+\frac{4}{3},\\
    0, & x_{j+1}\le x_j+\frac{7}{6} \text{ and } x_{j+2}\le x_{j+1}+\frac{7}{6},\\
    1, & \text{otherwise},
  \end{cases}
\end{equation}
while $\phi_j^{(R)}(\vec{x},\vec{\nu})$ is the configuration after the right-hopping process of $x_j$ summarised by the following table
\begin{equation}\label{eq:hopCondsR}
  \phi_j^{(R)}(\vec{x},\vec{\nu})=(\vec{x}^{\prime},\vec{\nu}^{\prime}),\qquad
  \begin{array}{c || c | c }
    \text{condition}
& \vec{x}^{\prime} & \vec{\nu}^{\prime} \\ \hline\hline
    \begin{aligned}
      x_j+\tfrac{5}{6}=&x_{j+1}=x_{j+2}-\tfrac{4}{3} \\
      \nu_{j}\neq &\nu_{j+1}=\nu_{j+2}
    \end{aligned} &
    \begin{aligned}
      x_{j}^{\prime}&= x_{j+1}-\tfrac{2}{3} \\
      x_{j+1}^{\prime}&= x_{j+2}-\tfrac{2}{3}\\
      x_{j+2}^{\prime}&= x_{j}+\tfrac{7}{3}
    \end{aligned} &
    \begin{aligned}
      \nu_j^{\prime}&=\nu_{j+1}\\
      \nu_{j+1}^{\prime}&=\nu_{j+2}\\
      \nu_{j+2}^{\prime}&=\nu_j
    \end{aligned}
    \\ \hline 
    \begin{aligned}
      &\nu_{j+1} \neq \nu_{j} \\
      \tfrac{5}{6}  \le &x_{j+1}-x_j \le \tfrac{3}{2}\\
      \tfrac{4}{3} \le  &x_{j+2}-x_{j+1}
    \end{aligned} &
    \begin{aligned}
      x_j^{\prime}&=x_{j+1}-\tfrac{2}{3} \\
      x_{j+1}^{\prime}&=x_{j}+\tfrac{5}{3}
    \end{aligned}
    & 
    \begin{aligned}
      \nu_j^{\prime}&=\nu_{j+1} \\ \nu_{j+1}^{\prime} &=\nu_j
    \end{aligned}
    \\ \hline
    x_{j+1}-x_{j} \ge \frac{11}{6}  &  x_j^{\prime}=x_{j}+1 & \nu_{j}^{\prime} = \nu_{j}
  \end{array}
\end{equation}
where we report only the entries of $\vec{x}$ and $\vec{\nu}$ that change (i.e.\ in each row we have $\nu_l^{\prime}=\nu_l$ and $x_l^{\prime}=x_l$ for all the other values of the subscript $l$).

\subsection{Action of \texorpdfstring{$Q^{(L)}$}{Q L} on quasiparticle coordinates}\label{sec:qsL}
We can similarly describe the action of $q_s^{(L)}$. In this case, the operator acts non-trivially only if one of the quasiparticles in the configuration has position
\begin{equation}\label{eq:leftHopCoords}
  x_j \in \left\{s,s+\frac{1}{3},s+\frac{1}{6}\right\},
\end{equation}
in which case the action of $q_s^{(L)}$ is given by
\begin{equation}
  q_{\lfloor 2x_j\rfloor/2}^{(L)} \ket{\vec{x};\vec{\nu}}=
  \begin{cases}
    0,& \nu_j=\nu_{j-1} \text{ and } x_{j-1}=x_j-\frac{4}{3},\\
    0,& x_{j-1}\ge x_j-\frac{7}{6} \text{ and } x_{j-2}\ge x_{j-1}-\frac{7}{6},\\
    \ket{\phi_j^{(L)}(\vec{x},\vec{\nu})},& \text{otherwise},
  \end{cases}
\end{equation}
where similarly as before $\phi_j^{(L)}(\vec{x},\vec{\nu})=(\vec{x}^{\prime},\vec{\nu}^{\prime})$ is defined by
\begin{equation}\label{eq:hopCondsL}
  \begin{array}{c || c | c }
    \text{condition}
& \vec{x}^{\prime} & \vec{\nu}^{\prime} \\ \hline\hline
    \begin{aligned}
      x_j-\tfrac{5}{6}=&x_{j-1}=x_{j-2}+\tfrac{4}{3} \\
      \nu_{j}\neq &\nu_{j-1}=\nu_{j-2}
    \end{aligned} &
    \begin{aligned}
      x_{j}^{\prime}&= x_{j-1}+\tfrac{2}{3} \\
      x_{j-1}^{\prime}&= x_{j-2}+\tfrac{2}{3}\\
      x_{j-2}^{\prime}&= x_{j}-\tfrac{7}{3}
    \end{aligned} &
    \begin{aligned}
      \nu_j^{\prime}&=\nu_{j-1}\\
      \nu_{j-1}^{\prime}&=\nu_{j-2}\\
      \nu_{j-2}^{\prime}&=\nu_j
    \end{aligned}
    \\ \hline
    \begin{aligned}
      &\nu_{j-1} \neq \nu_{j} \\
      \tfrac{5}{6}  \le &x_j-x_{j-1} \le \tfrac{3}{2}\\
      \tfrac{4}{3} \le  &x_{j-1}-x_{j-2}
    \end{aligned} &
    \begin{aligned}
      x_j^{\prime}&=x_{j-1}+\tfrac{2}{3} \\
      x_{j-1}^{\prime}&=x_{j}-\tfrac{5}{3}
    \end{aligned}
    &
    \begin{aligned}
      \nu_j^{\prime}&=\nu_{j-1} \\ \nu_{j-1}^{\prime} &=\nu_j
    \end{aligned}
    \\ \hline
    x_{j}-x_{j-1} \ge \frac{11}{6}  &  x_j^{\prime}=x_{j}-1 & \nu_{j}^{\prime} = \nu_{j}
  \end{array}.
\end{equation}

\subsection{Action of \texorpdfstring{$U$}{U} on quasiparticle coordinates} 
For completeness, we also express the action of the unperturbed unitary evolution operator on quasiparticle positions. If all the quasiparticles are well separated, the time-evolution operator simply moves each particle for $\frac{\nu}{3}$,
\begin{equation}\label{eq:Ufree}
  U\ket{\vec{x};\vec{\nu}}
  =
  \ket{x_1+\frac{\nu_1}{3},\ldots,x_N+\frac{\nu_N}{3};\vec{\nu}}.
\end{equation}
This prescription does not apply whenever the r.h.s.\ would be mapped out of the space spanned by configurations in $\mathcal{D}_{N^{-},N^{+}}$, or explicitly, for pairs of neighbours with $(\nu_j,\nu_{j+1})=(+,-)$ and $x_{j+1}-x_j < \frac{3}{2}$. Instead of a simple hop, the particles of the pair undergo an interacting scattering (cf.\ Figure~\ref{fig:QPinteraction}) with their positions changing as
\begin{equation}\label{eq:Ucollision}
  \begin{array}{c|c||c|c}
    (\nu_j,\nu_{j+1}) & x_{j+1}-x_j &(\nu_j',\nu_{j+1}') &(x_j',x_{j+1}')
    \\ \hline\hline
    (+,-) &\frac{5}{6} &(-,+) &(x_j,x_{j+1})+(-\frac{1}{6},\frac{1}{6}) \\[1mm]
    (+,-) &\frac{7}{6} &(-,+) &(x_j,x_{j+1})+(\frac{1}{6},-\frac{1}{6})
  \end{array}.
\end{equation}

\section{Exact eigenstates and Bethe ansatz} \label{sec:betheansatz}
Having constructed the dispersive operator and established how to write quasiparticle configurations in terms of our basis states, we now turn to the eigenvalue problem of the full Floquet operator $U(\omega)$. Since $U=U(0)$ and $Q$ commute, any simultaneous eigenstate of $U$ and $Q$ will automatically be an eigenstate of the full Floquet operator. For this we will use the coordinate Bethe ansatz, by assuming that the many-body scattering can be factorised into two-body scattering amplitudes, and show that this ansatz solves the eigenvalue equations. We therefore choose the numbers of left and right movers $N^{-}$, $N^{+}$, and postulate the following form for the many-body wavefunction
\begin{equation}\label{eq:genericAnsatz1}
	\ket{\Psi(\vec{k}^-,\vec{k}^+)} =
    \smashoperator{\sum_{(\vec{x},\vec{\nu})\in \mathcal{D}_{N^{-},N^{+}}}}
    \Psi(\vec{x}^{-},\vec{x}^{+})
    \ket{\vec{x}^-,\vec{x}^+}=
    \smashoperator[l]{\sum_{(\vec{x},\vec{\nu})\in \mathcal{D}_{N^{-},N^{+}}}}
    \smashoperator[r]{\sum\limits_{\substack{\sigma^- \in S_{N^-} \\ \sigma^+ \in S_{N^+}}}}
    \psi_{\sigma^{-},\sigma^{+}}(\vec{x}^{-},\vec{x}^{+})
    \ket{\vec{x}^-,\vec{x}^+},
\end{equation}
where $\mathcal{D}_{N^{-},N^{+}}$ represents the set of all quasiparticle configurations (cf.\ Eq.~\eqref{eq:setOfStates}), $\Psi(\vec{x}^{-},\vec{x}^{+})=\braket{\vec{x}^{-},\vec{x}^{+}\!\mid\!\Psi(\vec{k}^{-},\vec{k}^+)}$ is the amplitude\footnote{Note that here we suppress the explicit dependence on the momenta $(\vec{k}^{-},\vec{k}^{+})$ for the conciseness of notation.} corresponding to the configuration $(\vec{x}^{-},\vec{x}^{+})$, which we decompose into the sum of contributions $\psi_{\sigma^{-},\sigma^{+}}$ coming from different permutations $\sigma^{-}$, $\sigma^{+}$ of left and right-moving particle positions. The contribution coming from a given permutation of particles is then expressed as a plane wave with a permutation-dependent amplitude that accounts for the scattering of particles 
\begin{equation}
  \psi_{\sigma^{-},\sigma^{+}}(\vec{x}^{-},\vec{x}^{+})=
    \xi^{(-)}_{\sigma^-}\xi^{(+)}_{\sigma^+} \zeta_{\sigma^-,\sigma^+}(\vec{x}^-,\vec{x}^+) 
    \exp\biggl[i \sum_{\nu = \pm}\sum_{j=1}^{N^{\nu}}k_{\sigma^{\nu}(j)}^{\nu}x_j^{\nu}\biggr],
\end{equation}
where we assume that the amplitudes $\xi^{(\pm)}_{\sigma^{\pm}}$ and $\zeta_{\sigma^{-},\sigma^{+}}$ factorise into two-particle scattering contributions,
\begin{equation}\label{eq:defXiZeta}
  \xi_{\sigma}^{(\nu)} = (-1)^{|\sigma|}
  \prod\limits_{\substack{\sigma(l)>\sigma(j) \\ l <j}}
  S_{\nu \nu}(k^{\nu}_{\sigma(l)}, k^{\nu}_{\sigma(j)}),\qquad
  \zeta_{\sigma^-,\sigma^+}(\vec{x}^-,\vec{x}^+) 
  = \prod\limits_{x_j^+<x_l^-} S_{+-}(k^+_{\sigma^+(j)},k^-_{\sigma^-(l)}).
\end{equation}
Here $|\sigma|$ is the parity of the permutation $\sigma$, and we introduced the same-species $S$-matrix $S_{\nu\nu}$, as well as the opposite-species $S$-matrix $S_{+-}$, which are for now kept as free parameters of our ansatz. Note that above we chose the sign $(-1)^{|\sigma|}$ in the same-species amplitudes, as particles of the same species are indistinguishable and we expect them to asymptotically have fermionic properties, but this choice is arbitrary and only makes the resulting $S$-matrix simpler. On the other hand, particles of different kinds are distinguishable from each other, and therefore we cannot permute their momenta, but  we still expect to see a phase-shift whenever two oppositely-moving particles scatter. We take this into account by choosing a \emph{reference ordering} of particles to be that of all the $-$ particles to the left of $+$ particles, and the amplitude $\zeta_{\sigma^{-},\sigma^{+}}$ accounts for the pairwise scatterings that bring us from the reference ordering to that of a given configuration. We could have alternatively chosen a different reference ordering, and by requiring the following symmetry of the $S$-matrix
\begin{equation}
  S_{\nu_1,\nu_2}(k_1,k_2)=S^{-1}_{\nu_2,\nu_1}(k_2,k_1),
\end{equation}
we would get the same result up to an overall phase of the wavefunction.

From now on we first focus on $Q$, and then in Section~\ref{sec:Udiagonalisation} we will show that the eigenstates also diagonalise $U$. Our first step is thus to determine the $S$-matrices by considering the two-particle ($N^{+}=N^{-}=1$) and three-particle ($(N^{-},N^{+})\in\{(0,3),(3,0)\}$) sectors, and then show that the ansatz works for any sector in Section~\ref{sec:betheNqp}. Finally, we completely specify our ansatz in Section~\ref{sec:QuantConds} where we use the periodicity of the lattice to constrain the admissible particle momenta.

\subsection{Exact eigenstate for 2 particles} \label{sec:bethe2qp}
The simplest non-trivial sector has $N^+=N^-=1$. The ansatz reduces to
\begin{equation}\label{eq:ansatz2}
  \ket{\Psi(k^-,k^+)}=\smashoperator{\sum_{(x^{-},x^{+})\in\mathcal{D}_{1,1}}}
  \Psi(x^{-},x^{+}) \ket{x^{-},x^{+}},\qquad
  \Psi(x^{-},x^{+})=\zeta(x^-,x^+)\mathrm{e}^{i(k^-x^-+k^+x^+)},
\end{equation}
where $\mathcal{D}_{1,1}$ is the set of all allowed two-quasiparticle configurations and 
\begin{equation}\label{eq:zeta2qp}
\zeta(x^-,x^+)=
\begin{cases}
1, & x^-< x^+,\\
S_{+-}(k^+,k^-), & x^+<x^-.
\end{cases}
\end{equation}

We first consider configurations of quasiparticles that are sufficiently well-separated, i.e.\ $|x^{+}-x^{-}|\ge\frac{11}{6}$. In this case $Q$ creates a linear superposition of states where each quasiparticle moves for one unit cell
\begin{equation}
	Q\ket{x^-,x^+} =  \sum_{\delta = \pm 1} \bigl( \ket{x^-+\delta,x^+}+\ket{x^-,x^++\delta} \bigr),
\end{equation}
and the eigenvalue equation takes the following form
\begin{equation}\label{eq:2qpSmatQcalc}
\Lambda(k^-,k^+) \Psi(x^-,x^+) = \Psi(x^-+1,x^+)+ \Psi(x^--1,x^+)+ \Psi(x^-,x^++1)+ \Psi(x^-,x^+-1).
\end{equation}
The state~\eqref{eq:ansatz2} immediately satisfies this equation and gives the following eigenvalue for $Q$
\begin{equation}\label{eq:2qpQeig}
  \Lambda(k^-,k^+) = 2\left(\cos{(k^-)}+\cos{(k^+)}\right).
\end{equation}

We can now determine the scattering amplitude by requiring that the eigenvalue equation holds also when the particles are close together. There are $6$ terms that need to be considered separately, corresponding to relative positions $x^{+}-x^{-}\in\{\pm\frac{5}{6},\allowbreak\pm\frac{7}{6},\allowbreak\pm\frac{3}{2}\}$. Let us consider e.g.\ $x^{+}-x^{-}=\frac{5}{6}$, in which case we have to satisfy
\begin{equation}\label{eq:2wpSmatQcalc1}
  \Lambda(k^{-},k^{+})\Psi(x,x+\tfrac{5}{6})=
   \Psi(x-1,x+\tfrac{5}{6})
  +\Psi(x,x+\tfrac{11}{6})
  +\Psi(x+\tfrac{5}{3},x+\tfrac{1}{6})
  +\Psi(x+\tfrac{2}{3},x-\tfrac{5}{6}),
\end{equation}
where the first two terms on the r.h.s.\ retain the reference ordering, while the latter two have $x^{+}<x^{-}$ and as such acquire the factor $S_{+-}(k^{+},k^{-})$. Inserting the definition of $\Psi$, and using the known value of $\Lambda$ we obtain the $S$-matrix as
\begin{equation}\label{eq:2qpS}
S_{+-}(k^+,k^-) = \mathrm{e}^{\frac{2i}{3}(k^+-k^-)}.
\end{equation}
It is then straightforward to check that the same expression also solves the other $5$ equations. 

\subsection{Exact eigenstate for 3 particles} \label{sec:bethe3qp}
The next non-trivial sector, and the first to contain multiple quasiparticles of the same species, is that of $3$ particles of type $\nu\in\{+,-\}$ (cf.\ Eq.~\eqref{eq:qpconstraint}). In this sector (and in any single species sector) only the first three terms of~\eqref{eq:defQs} act non-trivially. These terms move a quasiparticle of either type by $\pm 1$, unless another particle is nearby in which case the term is eliminated from the superposition. 

Our ansatz is
\begin{equation}
  \Psi(x_1^\nu,x_2^\nu,x_3^\nu)=\sum_{\sigma\in S_3}\xi_{\sigma}^{(\nu)} 
  \exp\Big[i \sum\limits_{j=1}^3 k^\nu_{\sigma(j)}x^\nu_j\Big],
  \qquad
  \xi_{\sigma}^{(\nu)} = (-1)^{|\sigma|} 
  \smashoperator{\prod_{\substack{\sigma(l)>\sigma(j) \\ l<j}}}
  S_{\nu\nu}(k^\nu_{\sigma(l)},k^\nu_{\sigma(j)}).
\end{equation}
As before, we start with well-separated quasiparticles, i.e.\ $x_{j+1}^\nu - x_{j}^\nu> 4/3$. For these terms, the eigenvalue equation reads as
\begin{equation} \label{eq:3qpeigeqn}
  \begin{aligned}
    \Lambda 
    \Psi(x_1^\nu,x_2^\nu,x_3^\nu)=
    \smashoperator{\sum_{\delta\in\{+1,-1\}}}
    \big[&\Psi(x_1^\nu+\delta,x_2^\nu,x_3^\nu)+\Psi(x_1^\nu,x_2^\nu+\delta,x_3^\nu)
    +\Psi(x_1^\nu,x_2^\nu,x_3^\nu+\delta)\big],
  \end{aligned}
\end{equation}
which immediately determines the eigenvalue to be 
\begin{equation} \label{eq:3qpeigval}
  \Lambda(k_1^\nu,k_2^\nu,k_3^\nu) = 2\sum\limits_{j=1}^3 \cos{(k_j^\nu)}.
\end{equation}

To find the same-species $S$-matrix, we must consider configurations in which at least two neighbouring quasiparticles are at the minimal distance, i.e.\ $x_{j+1}^{\nu}-x_{j}^{\nu}=\frac{4}{3}$ for $j\in\{1,2\}$. In this case the corresponding eigenvalue equation looks like Eq.~\eqref{eq:3qpeigeqn} but without some of the terms on the r.h.s. This is solved by requiring the following boundary condition, which ensures that Eq.~\eqref{eq:3qpeigeqn} holds also in these cases 
\begin{equation}\label{eq:3qpdetermineS}
    \Psi(x^\nu_1,x^\nu_1+\tfrac{1}{3},x^\nu_3)=
    \Psi(x^\nu_1,x_2^{\nu},x_2^{\nu}+\tfrac{1}{3})=0,\qquad
  x_{1,2,3}^{\nu} \text{ arbitrary}.
\end{equation}
This condition finally gives the following $S$-matrix for the scattering between two particles of the same type
\begin{equation} \label{eq:3qpSmatrix}
S_{\nu \nu}(k_i^{\nu},k_j^{\nu}) = \mathrm{e}^{\frac{i}{3}(k_i^{\nu}-k_j^{\nu})}.
\end{equation}

\subsection{Bethe states for general particle numbers} \label{sec:betheNqp}
Having found the eigenstates in the two and three-quasiparticle sectors we have completely determined the unknown $S$-matrices and therefore also our ansatz. What remains to be done is to demonstrate that the ansatz satisfies the eigenvalue equation for an arbitrary number of quasiparticles. We do this by splitting $Q$ into left and right hopping parts, $Q=Q^{(L)}+Q^{(R)}$ (cf.\ Eq.~\eqref{eq:Hamiltonian}), and consider $Q^{(R/L)}$ separately.  

First we recall that $Q^{(R)}\ket{\vec{x},\vec{\nu}}$ can be conveniently expressed as a sum of local updates of quasiparticle positions
\begin{equation}
  Q^{(R)}\ket{\vec{x},\vec{\nu}}
  =\sum_{s\in\frac{1}{2}\mathbb{Z}_{2L}} q_s^{(R)}\ket{\vec{x},\vec{\nu}}
  =\sum_{j=1}^{N} q_{\frac{1}{2}\lceil 2x_j \rceil}^{(R)}\ket{\vec{x},\vec{\nu}}
  =\sum_{j=1}^{N} \theta_{j}^{(R)}(\vec{x},\vec{\nu})
  \ket{\phi_j^{(R)}(\vec{x},\vec{\nu})},
\end{equation}
where $\theta_j^{(R)}(\vec{x},\vec{\nu})\in\{0,1\}$ encodes local conditions under which $q_{\frac{1}{2}\lceil 2x_j\rceil}^{(R)}$ acts non-trivially on the basis state (cf.\ Eq.~\eqref{eq:thetaJExplicit}), and $\phi^{(R)}_j(\vec{x},\vec{\nu})$ gives updated coordinates after the hop (cf.\ Eq.~\eqref{eq:hopCondsR}). Using this decomposition we can then express the following overlap
\begin{equation}\label{eq:ProofStart}
  \begin{aligned}
    \bra{\vec{x},\vec{\nu}}Q^{(L)}\ket{\Psi(\vec{k}^-,\vec{k}^+)} &= 
    \bra{\vec{x},\vec{\nu}}
    Q^{(R)\,\dagger}\ket{\Psi(\vec{k}^-,\vec{k}^+)} \\
    &= \sum_{j=1}^N 
    \bra{\vec{x},\vec{\nu}} 
    q_{\frac{1}{2}\lceil 2 x_j\rceil}^{(R)\,\dagger}
    \ket{\Psi(\vec{k}^-,\vec{k}^+)} 
    =\sum_{j=1}^N \theta_{j}^{(R)}(\vec{x},\vec{\nu})
    \Psi(\phi_j^{(R)}(\vec{x},\vec{\nu}))\\
    &=\sum_{j=1}^N \theta_{j}^{(R)}(\vec{x},\vec{\nu})
    \sum_{\sigma}
    \psi_{\sigma}(\phi_j^{(R)}(\vec{x},\vec{\nu})),
  \end{aligned}
\end{equation}
where we for conciseness of notation use $\sigma$ to denote the combined permutation of all particles and $\vec{k}$ the combined momentum vector, so that
\begin{equation}\label{eq:simplifiedNotation}
  \sigma(j)=\sigma^{\nu_j}(r),\qquad
  k_j=k^{\nu_j}_r,\qquad x_j=x^{\nu_j}_{r},
\end{equation}
with $r$ denoting the position of $x_j$ in the string $\vec{x}^{\nu_j}$.

As long as $\theta_j^{(R)}(\vec{x},\vec{\nu})=1$ our ansatz satisfies the condition
\begin{equation}\label{eq:RelShown1}
  \psi_{\sigma}(\phi_j^{(R)}(\vec{x},\vec{\nu}))=
  \mathrm{e}^{i k_{\sigma(j)}}\psi_{\sigma}(\vec{x},\vec{\nu}).
\end{equation}
This is straightforward to see for configurations with $x_{j+1}-x_j\ge \frac{11}{6}$ as in this case the only coordinate that changes is $x_j\to x_j^{\prime}=x_j+1$ (cf.\ Eq.~\eqref{eq:hopCondsR}), but as we explicitly verify in Appendix~\ref{app:QProof} it holds for all the cases when two neighbouring particles are close-by as well. Moreover, for configurations with $\theta_j^{(R)}(\vec{x},\vec{\nu})=0$ we can show (cf.\ Appendix~\ref{app:QProof2}) 
\begin{equation}\label{eq:RelShown2}
  \sum_{\sigma}\mathrm{e}^{i k_{\sigma(j)}}\psi_{\sigma}(\vec{x},\vec{\nu})=0.
\end{equation}
Using now these two conditions on the r.h.s.\ of Eq.~\eqref{eq:ProofStart} allows us to rewrite it as
\begin{equation}\label{eq:sumOverAll}
  \bra{\vec{x},\vec{\nu}}Q^{(L)} \ket{\Psi(\vec{k}^-,\vec{k}^+)} = 
    \sum_{j=1}^N 
    \sum_{\sigma}
  \mathrm{e}^{i k_{\sigma(j)}}\psi_{\sigma}(\vec{x},\vec{\nu})
  =\left(\sum_{j=1}^N\mathrm{e}^{i k_j}\right)
  \sum_{\sigma}
  \psi_{\sigma}(\vec{x},\vec{\nu}),
\end{equation}
and so we have obtained
\begin{equation}
  \bra{\vec{x},\vec{\nu}}Q^{(L)} \ket{\Psi(\vec{k}^-,\vec{k}^+)} = 
    \Lambda^{(L)}
    \braket{\vec{x},\vec{\nu}\!\mid\!\Psi(\vec{k}^-,\vec{k}^+)},
    \quad\text{with}\quad
    \Lambda^{(L)}=\sum_{j=1}^N\mathrm{e}^{i k_j}.
\end{equation}
Since this holds for \emph{any} basis state from the sector with a given number of particles, we have shown that $\ket{\Psi(\vec{k}^{-},\vec{k}^{+})}$ is indeed an eigenstate of $Q^{(L)}$ with the eigenvalue $\Lambda^{(L)}$. With an analogous argument we can show that the Bethe state is also an eigenvector of $Q^{(R)}$ with an eigenvalue $\Lambda^{(R)}=\Lambda^{(L)\,\ast}$ so that we finally obtain
\begin{equation}
  Q\ket{\Psi(\vec{k}^{-},\vec{k}^{+})}
  =\Lambda(\vec{k}^{-},\vec{k}^{+})\ket{\Psi(\vec{k}^{-},\vec{k}^{+})},\quad
  \Lambda(\vec{k}^{-},\vec{k}^{+})=\smashoperator[l]{\sum_{\nu\in\{+,-\}}}\sum_{j=1}^{N^{\nu}}
  \left(\mathrm{e}^{i k_j^{\nu}} +\mathrm{e}^{-i k_j^{\nu}}\right).
\end{equation}

\subsection{Quantisation conditions}\label{sec:QuantConds}
We conclude the discussion of the eigenstates of the charge $Q$ by determining the set of allowed momenta by imposing the periodic boundary conditions on the amplitude. We require that the amplitude stays invariant when the position of the first particle $x_1$ is replaced by $x_1+L$, or explicitly 
\begin{equation}
  \Psi(x_1,x_2,\ldots,x_{N};\nu_1,\ldots,\nu_N)=
  \Psi(x_2,\ldots,x_{N},x_1+L;\nu_2,\ldots,\nu_N,\nu_1)
\end{equation}
for all $(\vec{x},\vec{\nu})\in\mathcal{D}_{N^{-},N^{+}}$. To satisfy these conditions, let us consider a contribution to $\Psi(\vec{x},\vec{\nu})$ coming from a choice of $\sigma^{\pm}$ so that $\sigma^{\nu}(1)=j$ with $\nu=\nu_1$. Then the periodic boundary conditions are satisfied by requiring that the phase change due to a particle moving from $x_1^{\nu}$ to $x_1^{\nu}+L$ is compensated by all the phase shifts occurring by scattering with the other particles,
\begin{equation}
  \mathrm{e}^{ik_j^{\nu}L} = -(-1)^{N^{\nu}} 
  \prod_{\substack{j'=1 \\ j' \neq j}}^{N^{\nu}}
  S_{\nu\nu}(k_j^{\nu},k_{j'}^{\nu})
  \prod_{l=1}^{N^{-{\nu}}}
  S_{\nu\ -{\nu}}(k_j^{\nu},k_{l}^{-{\nu}}).
\end{equation}
The quantisation condition can be conveniently recast as
\begin{equation}\label{eq:fullquantconds}
  k_j^{\nu}=\frac{2\pi}{L} I_j^{\nu} 
  + \frac{1}{3L}\sum_{\substack{l=1\\l\neq j}}^{N^{\nu}} (k_j^{\nu}-k_l^{\nu})
  + \frac{2}{3L}\sum_{l=1}^{N^{-\nu}} (k_j^{\nu}-k_l^{-\nu}),
\end{equation}
where $I_j^{\nu}$ are Bethe (half-)integers,
\begin{equation}
	I_j^{\nu} \in \begin{cases}
	\mathbb{Z}, \quad &N^{\nu} \ \text{odd}, \\
	\mathbb{Z}+\tfrac{1}{2}, \quad &N^{\nu} \ \text{even}.
	\end{cases}
\end{equation}

\subsection{Diagonalisation of the unitary evolution operator}\label{sec:Udiagonalisation}
Having determined the eigenstates of $Q$, we now turn to the bare unitary evolution operator $U$. Since these operators commute in the projected subspace, they can be simultaneously diagonalised and what remains to be done is to show that the wavefunction~\eqref{eq:genericAnsatz1} is also an eigenstate of $U$, or explicitly
\begin{equation}
  U\ket{\Psi(\vec{k}^{-},\vec{k}^{+})}
  =\lambda_0(\vec{k}^{-},\vec{k}^{+}) \ket{\Psi(\vec{k}^{-},\vec{k}^{+})}.
\end{equation}

To find the eigenvalue $\lambda_0$ we first consider a configuration $\ket{\vec{x}^{-},\vec{x}^+}$ of well-separated particles in which case $U$ moves each particle of species $\nu$ by $\nu/3$ (and $U^{\dagger}$ by $-\nu/3$), giving
\begin{equation}\label{eq:wellSepU}
\begin{aligned}
  \lambda_0(\vec{k}^{-},\vec{k}^{+})\Psi(\vec{x}^{-},\vec{x}^{+})
  &=\bra{\vec{x}^{-},\vec{x}^{+}}U\ket{\Psi(\vec{k}^{-},\vec{k}^{+})}\\
  &=\Psi(\vec{x}^{-}+\frac{1}{3},\vec{x}^{+}-\frac{1}{3})
  =\exp\Big[\frac{i}{3} \Big(\sum_{j=1}^{N^{-}}k_j^{-} -\sum_{j=1}^{N^{+}}k_j^{+}\Big)\Big]
  \Psi(\vec{x}^{-},\vec{x}^{+}),
\end{aligned}
\end{equation}
and we have obtained the value of the eigenvalue as
\begin{equation}
  \lambda_0(\vec{k}^{-},\vec{k}^{+})=
  \exp\Big[\frac{i}{3} \Big(\sum_{j=1}^{N^{-}}k_j^{-} -\sum_{j=1}^{N^{+}}k_j^{+}\Big)\Big].
\end{equation}
In Appendix~\ref{app:UProof} we show that the above equation holds also for all the other configurations of particles.

Finally, we conclude this section by observing that $\ket{\Psi(\vec{k}^{-},\vec{k}^{+})}$ is trivially also the eigenstate of the \emph{deformed} time-evolution operator $U(\omega)$, with the eigenvalue 
\begin{equation}\label{eq:fullEigValue}
  \lambda_{\omega}(\vec{k}^{-},\vec{k}^{+})
  =\lambda_0(\vec{k}^{-},\vec{k}^{+})
  \exp\left[-i \omega \Lambda(\vec{k}^{-},\vec{k}^{+})\right]
  =\exp\Big[-i\smashoperator[l]{\sum_{\nu\in\{-,+\}}}\sum_{j=1}^{N^\nu} 
  \big(\frac{\nu}{3} k_j^{\nu} +2 \omega \cos k_j^{\nu} \big) \Big].
\end{equation}
As $\omega\to 0$ we recover the unperturbed eigenvalue $\lambda_0$.

\section{Thermodynamic Bethe ansatz}\label{sec:TBA}
We briefly discuss the thermodynamics of the model, following the usual thermodynamic Bethe ansatz~\cite{takahashi1999thermodynamics} (TBA) procedure. In particular, we start with the quantisation conditions~\eqref{eq:fullquantconds}, and introduce the \emph{counting functions}
\begin{equation}\label{eq:defCount1}
	c^{\nu}(k)=k - \frac{1}{3L}\sum_{l=1}^{N^{\nu}}(k-k_l^{\nu})-\frac{2}{3L}\sum_{l=1}^{N^{-\nu}}(k-k_l^{-\nu}),
\end{equation}
which for a state given by a set of Bethe integers $\{I_j\}^{\nu}$ define a continuous function of momentum $k$ with the property
\begin{equation}\label{eq:defCount2}
  c^{\nu}(k_j^{\nu})=\frac{2\pi}{L} I_j^{\nu}.
\end{equation}
Using this, as well as the fact that $c^{\nu}(k)$ is monotonically increasing, we can interpret it as enumerating the available momenta of a species. Whenever $c^{\nu}(k)$ increases by $2\pi/L$ we obtain a new quantum number, which is either occupied --- and therefore corresponds to a $k_j^{\nu}$ as above --- or non-occupied, and we refer to it as a \emph{hole}. Taking the thermodynamic limit by scaling the total number of particles with the system size, we can define the \emph{total density of states} $\rho_{\rm t}$ as the sum of densities of particles and holes ($\rho$ and $\rho_{\rm h}$ respectively),
\begin{equation}
  \rho_{\rm t}^{\nu}(k)= \rho^{\nu}(k)+\rho_{\rm h}^{\nu}(k),
\end{equation}
so that the thermodynamic limit of the counting function can be written as
\begin{equation}
	c^{\nu}(k)-c^{\nu}(-\pi) 
    = 2\pi \int\limits_{-\pi}^{k} dq \left[\rho_{\rm t}^{\nu}(q)\right].
\end{equation}
We obtain the total density of states for a given species of particle by differentiating the above expression
\begin{equation}\label{eq:totalDensityEqn}
  \frac{d c^{\nu}(k)}{d k} = 2 \pi \rho_{\rm t}^{\nu}(k) = 1 - \frac{1}{3}\int_{-\pi}^{\pi} dq \, \rho^{\nu}(q) - \frac{2}{3}\int_{-\pi}^{\pi} dq \, \rho^{-\nu}(q).
\end{equation}
We can then introduce the scattering kernel
\begin{equation}
	T_{\nu\nu^{\prime}}(k,q)= -i \, \partial_k \log{S_{\nu\nu^{\prime}}}(k,q) = \begin{cases}
		\frac{1}{3}, \quad \text{if} \,\,\, \nu = \nu^{\prime}, \\
		\frac{2}{3}, \quad \text{if} \,\,\, \nu \neq \nu^{\prime},
	\end{cases}
\end{equation}
which is momentum independent. Therefore we can succinctly express Eq.~\eqref{eq:totalDensityEqn} as
\begin{equation} \label{eq:densityAsKernelnew}
	2\pi \rho^{\nu}_{\rm t}(k) =  
    1 - \sum_{\nu^{\prime}=\pm}\int_{-\pi}^{\pi} dq \, T_{\nu \nu^{\prime}}\rho^{\nu^{\prime}}(q)
        = 1 - \frac{1}{3} n^{\nu}-\frac{2}{3} n^{-\nu},
\end{equation}
where we have also introduced densities of particles $n^{\nu}=\lim_{L\to\infty} N^{\nu}/L$
\begin{equation}
  n^{\nu}=\int_{-\pi}^{\pi} dk\,\rho^{\nu}(k).
\end{equation}
We note that these equations are analogous to those of Rule 54 obtained in Ref.~\cite{friedman2019integrable}, with the appropriately changed factors due to the different nature of quasiparticle scattering. 

Let us now consider the partition function of the generalised Gibbs ensemble (GGE) specified by the two chemical potentials corresponding to numbers of left and right moving particles, 
\begin{equation}\label{eq:partitionFunc}
	\mathcal{Z} = \tr_{\mathcal{H}_P}\exp\left(\sum_{\nu=\pm}\mu^{\nu}N^{\nu}\right) 
    \simeq \int \mathcal{D}[\rho^-,\rho^+]\,\mathrm{e}^{-Lg[\rho^-,\rho^+]}.
\end{equation}
Here $g[\rho^{-},\rho^{+}]$ is the extensive part of the generalised free energy,
\begin{align}\label{eq:GibbsDensity}
	g[\rho^-,\rho^+] =
	\sum_{\nu = \pm} \int_{-\pi}^{\pi} dk \left[-\mu^{\nu}\rho^{\nu}(k)\right] - s_{YY}[\rho^-,\rho^+],
\end{align}
where $\mu^{\pm}$ are chemical potentials and $s_{YY}[\rho^{\nu}]$ is the Yang-Yang entropy density functional,
\begin{equation}
  s_{YY}[\rho^-,\rho^+]=\sum_{\nu=\pm}\int_{-\pi}^{\pi} dk \left[\rho^{\nu}_{\rm t}(k)\log\rho^{\nu}_{\rm t}(k)-\rho^{\nu}(k)\log\rho^{\nu}(k)-\rho^{\nu}_{\rm{h}}(k)\log\rho^{\nu}_{\rm{h}}(k) \right].
\end{equation}

In the large $L$ limit, the leading contribution to Eq.~\eqref{eq:partitionFunc} is given by the saddle-point approximation, which requires us to minimise $g[\rho^-,\rho^+]$ with respect to the densities of particles and holes and subject to Eq.~\eqref{eq:densityAsKernelnew}. Through standard manipulations (with details found in appendix~\ref{app:TBAcalculation}), we obtain the leading contribution to the free-energy density and partition function to be
\begin{equation}
	g_{*} = -\sum_{\nu = \pm} \log(1+(\eta^{\nu})^{-1}),\qquad
	\mathcal{Z} \simeq \mathrm{e}^{-Lg_*}=[1+(\eta^{-})^{-1}]^L[1+(\eta^{+})^{-1}]^L,
\end{equation}
where the $\eta$ functions are defined as
\begin{equation}
  \eta^{\nu}(k)=\frac{\rho_{\rm h}^{\nu}(k)}{\rho^{\nu}(k)},
\end{equation}
and satisfy the TBA equation
\begin{equation}\label{eq:TBAequations}
\log{\eta^{\nu}}(k)=-\mu^{\nu} + \sum\limits_{\nu^{\prime}=\pm}\int_{-\pi}^{\pi} \frac{dq}{2\pi}T_{\nu \nu^{\prime}} \log(1+(\eta^{\nu^{\prime}}(q))^{-1}).
\end{equation}
Since the kernel and densities are momentum-independent, also $\eta^{\nu}$ are $k$-independent and we can rephrase the TBA equations as 
\begin{equation}
	\log{\eta^{\nu}} 
    = -\mu^{\nu}+\frac{1}{3}\log(1+(\eta^{\nu})^{-1})+\frac{2}{3}\log(1+(\eta^{-\nu})^{-1}),
\end{equation}
which coincides with the equations obtained in~\cite{klobas2026exact}. 

We finish this section by considering the hydrodynamic description of the model, given by generalised hydrodynamics (GHD)~\cite{bertini2016transport,castroalvaredo2016emergent,doyon2020lecture}. In this regime, the system is divided into fluid cells that are locally in equilibrium described by a GGE characterised by space-time dependent densities $\rho^{\nu}(k;x,t)$. At the Euler scale, the evolution of these local states is governed by the GHD equation
\begin{equation}
	\partial_{t} \vartheta^{\nu}(k;x,t) 
    + v^{\nu}_{\text{eff}}(k;x,t) \partial_x \vartheta^{\nu}(k;x,t) = 0,
\end{equation}
where $v_{\text{eff}}^{\nu}(k;x,t)$ describes how a quasiparticle of species $\nu$ moves through the interacting background of other quasiparticles and $\vartheta^{\nu}$ is the \emph{filling function} (i.e.\ the fraction of Bethe states occupied by species $\nu$),
\begin{equation}
  \vartheta^{\nu}(k) = \frac{\rho^{\nu}(k)}{\rho^{\nu}_{\rm t}(k)} 
    = \frac{1}{1 + \eta^{\nu}(k)}.
\end{equation}
In our case the filling functions are momentum independent, therefore following Ref.~\cite{doyon2020lecture} we can write this effective velocity as
\begin{equation}
	v^{\nu}_{\text{eff}}(k;x,t) 
    = e^{\nu \, \prime}(k)
    +\sum_{\nu^{\prime}=\pm}T_{\nu \nu^{\prime}}\int_{-\pi}^{\pi}dq\, \rho^{\nu^{\prime}}(q;x,t)\left[v^{\nu}_{\text{eff}}(k;x,t)-v^{\nu^{\prime}}_{\text{eff}}(q;x,t)\right],
\end{equation}
where
\begin{equation}
  e^{\nu \, \prime}(k) = \nu/3 - 2\omega \sin{k}
\end{equation}
is the derivative of the bare quasienergy from Eq.~\eqref{eq:fullEigValue}. Evaluating this gives us the effective velocity as 
\begin{equation}
	v^{\nu}_{\text{eff}}(k)
    =\frac{\nu(1+\vartheta^{-\nu})-2\omega (3+\vartheta^++\vartheta^--\vartheta^+\vartheta^-)\sin{k}}{3-\vartheta^{-\nu}}.
\end{equation}
In the limit $\omega\to 0$ of the original model the effective velocity reduces to
\begin{equation}
  \left. v^{\nu}_{\text{eff}}(k)\right|_{\omega\to 0}
  =\frac{\nu(1+\vartheta^{-\nu})}{3-\vartheta^{-\nu}}.
\end{equation}
As the density of particles is increased, the effective velocity increases from $1/3$ up to $1$, which coincides with the maximal velocity allowed by the locality of time-evolution. In contrast to Rule 54~\cite{friedman2019integrable}, the interactions \emph{speed up} the particles rather than slowing them down, which is consistent with the repulsive nature of the interactions. Note that one could also consider higher-order corrections in the hydrodynamic expansion~\cite{denardis2022correlation,krajnik2026theory}, but this goes beyond the scope of the present work.

\section{Conclusion}\label{sec:conclusions}
In this paper we derived the coordinate Bethe ansatz solution of the Rule 201 model in the Rydberg-constrained sector. We first constructed a charge $Q$ of the model that commutes with the time-evolution operator in the Rydberg-constrained sector, and introduce a deformed time-evolution operator $U(\omega)=\mathrm{e}^{-i\omega Q}U$. Then we diagonalise $Q$ by (i) assuming a Bethe ansatz form of its eigenstates, (ii) determining the scattering amplitudes by explicitly solving few-particle sectors, and (iii) showing that the ansatz works for any number of particles, and additionally also diagonalises the bare time-evolution operator $U$. Finally, we used the newly obtained Bethe equations to characterise a family of thermodynamic states and reproduce an independent result for partition function from Ref.~\cite{klobas2026exact}.

This paper opens several interesting potential directions. An immediate one would be to study dynamics from inhomogeneous initial states. Since the unperturbed model is classical it can be efficiently simulated, and we are able to compare it with hydrodynamic predictions~\cite{bertini2016transport,castroalvaredo2016emergent,doyon2020lecture}. Moreover, the model allows for exact description of multi-time correlation functions by characterising exactly its space-like dynamics~\cite{klobas2026exact,yang2026solving}. It would be interesting to generalise it to be able to describe full counting statistics and entanglement entropies to compare with predictions of the so-called ``space-time duality'' approach~\cite{bertini2022growth,bertini2023nonequilibrium,bertini2024dynamics}. Another question concerns the nature of excitations in this model: quasiparticles are domain walls between two different vacuum configurations, and a particle moving in one direction can be realised in three different ways. In our formulation of the Bethe ansatz, we treat all three of them on equal footing, and it would be interesting to find a setting where the three realisations induce different many-body effects. Finally, from the technical point of view, an important question is how to formulate the Yang-Baxter integrability of the model. We believe this could be resolved by applying the machinery developed in Refs.~\cite{gombor2021integrable,gombor2024integrable} and combine it with the insights of Ref.~\cite{corcoran2025integrable}. The first step would be to find a family $Q(\Delta)$ of charges commuting with $U$, for which the charge $Q$ identified here can serve as a useful point of departure.

\section*{Acknowledgements}
We would like to thank Gabriel Almeida, Jakob Bannister, Bruno Bertini, Fabian Essler, Paul Fendley, Oleksandr Gamayun, Chiara Paletta, Samuel Pickering, and Colin Rylands for insightful discussions, and Bruno Bertini and D\'avid Horv\'ath for a careful reading of the manuscript. 


\begin{appendix}
  \addtocontents{toc}{\protect\setcounter{tocdepth}{1}}
\numberwithin{equation}{section}
\section{Construction of the operator \texorpdfstring{$Q$}{Q}}\label{app:constructingQ}
  We wish our operator $Q$ to move quasiparticle positions to left or right for one unit cell, and do it consistently so that it commutes with the time-evolution operator. We do this iteratively: first we define $Q^{(0)}$ as an operator that acts appropriately on an isolated quasiparticle. Then we consider the two-quasiparticle sector, and add appropriate terms to $Q^{(0)}$ so that the resulting operator $Q^{(1)}$ commutes with $U$ in this sector. We keep iterating this procedure: consider a sector with a higher number of particles, and add terms to $Q^{(j)}$ so that $Q^{(j+1)}$ commutes with $U$ in this sector. We stop when increasing the number of quasiparticles does not yield any new terms. At that point we then verify that the resulting operator commutes in the full sector $\mathcal{H}_P$.
 
\paragraph{Initial guess.}
From Table~\ref{tab:qpdetection} we get that $Q^{(0)}$ needs three different local terms with their Hermitian conjugates,
\begin{equation}\label{eq:freePartQ}
  \begin{gathered}
    Q^{(0)}=\sum\limits_{s\in\frac{1}{2}\mathbb{Z}_{2L}}
  \left[q^{(1)}_s + q^{(2)}_s + q^{(3)}_s 
    +q^{(1)\,\dagger}_s +q^{(2)\,\dagger}_s +q^{(3)\,\dagger}_s \right],\\
    q_s^{(1)} =\ketbra{000001}{000101}_s,\quad
    q_s^{(2)} =\ketbra{101000}{100000}_s,\quad
    q_s^{(3)} = \ketbra{101001}{100101}_s.
  \end{gathered}
\end{equation}

\paragraph{2-particle sector.}
  We first consider the simplest non-trivial sector, that which has one left and one right moving quasiparticle. If the quasiparticles are well-separated (i.e. $x^+-x^-$>2), then Eq.~\eqref{eq:freePartQ} acts independently on each quasiparticle shifting their position by $\pm 1$, and both the quasiparticles evolve as free particles under $U$, therefore the two operations commute. This suggests that it suffices to check the cases where the particles are close to each other so that they interact, or so that $Q^{(0)}$ could bring them into the interaction range. Acting with both $Q^{(0)}$ and $U$ on such configurations allows us to find all the extra terms that constitute $Q^{(1)}$.

To be explicit, let us consider a chain of $2L=16$ sites with a right-moving quasiparticle at $x^+=7/2$ and a left-moving quasiparticle at $x^-=14/3$. The initial state and its image under $U$ are given by
\begin{equation}
\ket{c} = \ket{0000000010000000}, \quad U\ket{c} = \ket{1010101000101010} \equiv \ket{u},
\end{equation}
  Acting with $Q^{(0)}$ and $U$ on them we get
\begin{align}
	Q^{(0)} U\ket{c} &= 
    \ket{1010101000001010} + \ket{1010100000101010} \equiv \ket{A} + \ket{B}, \\
	U Q^{(0)}\ket{c} &= 
    \ket{1010100100101010} + \ket{1010101001001010} \equiv \ket{C} + \ket{D}, 
\end{align}
and therefore we need the following two processes in $Q^{(1)}$ to make the dispersion operator commute with $U$ when acting on these states,
\begin{equation}
	\begin{aligned}
\ket{u}= {\setlength{\fboxsep}{2pt}\ket{1010\,\boxed{1010001}\,01010}} &\longrightarrow {\setlength{\fboxsep}{2pt}\ket{1010\,\boxed{1001001}\,01010}} = \ket{C}, \\
\ket{u} = {\setlength{\fboxsep}{2pt}\ket{101010\,\boxed{1000101}\,010}} &\longrightarrow  {\setlength{\fboxsep}{2pt}\ket{101010\,\boxed{1001001}\,010}} = \ket{D},
	\end{aligned}
\end{equation}
where the boxes identify the replacements that generate $\ket{C}$ in the first line and $\ket{D}$ in the second line from $\ket{u}$. These give us the operators $q_2^{(5) \dagger}$ and $q_3^{(4)}$, defined as
\begin{equation}
	q_s^{(4)} = \ketbra{1001001}{1000101}_s, \qquad q_s^{(5)}=\ketbra{1010001}{1001001}_s.
\end{equation}
For the reverse ordering, we need the two states that $U$ maps to $\ket{A}$ and $\ket{B}$. Since $U$ is reversible, we can apply the inverse such that
\begin{equation}
	\begin{aligned}
	U^{-1}\ket{A} = {\setlength{\fboxsep}{2pt}\ket{00000\,\boxed{00001000}\,000}} &\longleftarrow {\setlength{\fboxsep}{2pt}\ket{00000\,\boxed{00010000}\,000}} = \ket{c}, \\
	U^{-1}\ket{B} = {\setlength{\fboxsep}{2pt}\ket{0000\,\boxed{00010000}\,0000}} &\longleftarrow {\setlength{\fboxsep}{2pt}\ket{0000\,\boxed{00001000}\,0000}} = \ket{c},
	\end{aligned}
\end{equation}
where in this case, the first line gives us $q_{5/2}^{(6)}$ and the second line gives us $q_{2}^{(6)\dagger}$ with
\begin{equation}
	q_{s}^{(6)} = \ketbra{00001000}{00010000}_s.
\end{equation}
It is straightforward to see that these processes are enough for $Q^{(1)}$ to commute with $U$ for an arbitrary state with $2$ quasiparticles,
\begin{equation}
  Q^{(1)} =
    Q^{(0)}+\sum\limits_{s\in\frac{1}{2}\mathbb{Z}_{2L}}
  \left[q^{(4)}_s + q^{(5)}_s + q^{(6)}_s 
    +q^{(4)\,\dagger}_s +q^{(5)\,\dagger}_s +q^{(6)\,\dagger}_s \right].
\end{equation}

\paragraph{3-particle sector.} 
The only two sectors with three quasiparticles are $(N^{+},N^{-})\in\{(3,0),(0,3)\}$. In both cases $U$ commutes directly with $Q^{(0)}$ and we get no new terms.

\paragraph{4-particle sector.}
The next (and final) new term comes in the four quasiparticle sector, which can only be realised as $N^{+}=N^{-}=2$. Consider the state $\ket{a}$ and its time-evolved counterpart $\ket{v}$,
\begin{equation}
	\ket{a} = \ket{0000001000101010}, \qquad \ket{v} = U\ket{a} = \ket{1010100010010100},
\end{equation}
which gives
\begin{equation}
	\left(UQ^{(1)}-Q^{(1)}U\right) \ket{a} = U q_{3}^{(4)}\ket{a} = \ket{1010100100010100} \equiv \ket{w}.
\end{equation}
The required transition is therefore
\begin{equation}
	\ket{v}= {\setlength{\fboxsep}{2pt}\ket{1010\,\boxed{10001001}\,0100}} \longrightarrow {\setlength{\fboxsep}{2pt}\ket{1010\,\boxed{10010001}\,0100}} = \ket{w}.
\end{equation}
This gives us the $7$-th (and final) process
\begin{equation}
	q_s^{(7)} = \ketbra{10010001}{10001001}_s,\qquad
  Q^{(2)} =
    Q^{(1)}+\sum\limits_{s\in\frac{1}{2}\mathbb{Z}_{2L}}
  \left[q^{(7)}_s + q^{(7)\,\dagger}_s \right].
\end{equation}
One can again verify that this immediately implies that $Q^{(2)}$ and $U$ commute for any state from the $4$-particle sector.

\paragraph{Generic sector.}
For finite sizes we can explicitly check that the operator $Q$ obtained above commutes with the time-evolution operator on the full projected subspace $\mathcal{H}_P$, and we conclude that we have found the operator as 
\begin{equation}
	Q= Q^{(2)}.
\end{equation}
One can then also analytically (with a help of a computer algebra system) or exactly numerically verify that this holds for any system size, by modifying the procedure outlined in Section~7 of Ref.~\cite{prosen2007chaos}, where one can exploit the finite support of the local terms in $Q$ and compute their evolution under $(U^\dagger(\cdot)U)$, showing $U^{\dagger} Q U - Q$ vanishes when projected to the restricted subspace. We will not give further details on this, as the fact that Bethe states simultaneously diagonalise both $U$ and $Q$ suggest that they have to commute. 
\section{Eigenvalue equation for \texorpdfstring{$Q$}{Q}}\label{app:explicitQproof}
In this appendix, we verify that our ansatz $\ket{\Psi(\vec{k}^-,\vec{k}^+)}$ is an eigenstate of $Q$ for arbitrary (allowed) particle numbers $N^{\pm}$. We will focus on the case of $Q^{(L)}$ by using the fact that $Q^{(L)}=Q^{(R)\dagger}$, and then briefly show that Eq.~\eqref{eq:genericAnsatz1} is also an eigenstate of $Q^{(R)}$ by a symmetry argument in Appendix~\ref{app:QReigenvalue}. In particular this amounts to two main cases: first in App.~\ref{app:QProof} we must show that Eq.~\eqref{eq:RelShown1} holds for all cases listed in Eq.~\eqref{eq:hopCondsR}; second, in App.~\ref{app:QProof2}, we show that Eq.~\eqref{eq:RelShown2} holds in the cases where Eq.~\eqref{eq:thetaJExplicit} is equal to zero. We summarise this in Table~\ref{tab:proofConds}. Note for the purposes of this appendix we will be using the simplified notation introduced in Eq.~\eqref{eq:simplifiedNotation}.

\subsection{Allowed terms}\label{app:QProof}
For cases~I--III in Table~\ref{tab:proofConds}, we fix the permutations $\sigma$ and as such both factors of $\xi_{\sigma^{\pm}}^{(\pm)}$ remain unchanged after applying $Q^{(R)}$. We then show that the amplitude, $\psi_{\sigma}(\vec{x}^{\prime},\vec{\nu}^{\prime})$, after applying the local update can be expressed as the original amplitude multiplied by $\mathrm{e}^{ik_{\sigma(j)}}$, which verifies Eq.~\eqref{eq:RelShown1} for all allowed cases.

\paragraph{Case I.}
In this case, the update shifts $x_j$ to $x_j +1$ while leaving all other particles unchanged. Moreover, this preserves the ordering of opposite species particles so $\zeta_{\sigma}(\phi_j^{(R)}(\vec{x},\vec{\nu}))=\zeta_{\sigma}(\vec{x},\vec{\nu})$. Thus, the only factor that changes is the plane-wave factor corresponding to the $j$\textsuperscript{th} particle which gives
\begin{equation}
  \psi_{\sigma}(\phi_j^{(R)}(\vec{x},\vec{\nu}))
  =\mathrm{e}^{i k_{\sigma(j)}(x_j+1)-ik_{\sigma(j)}x_j}\psi_{\sigma}(\vec{x},\vec{\nu})=\mathrm{e}^{ik_{\sigma(j)}}\psi_{\sigma}(\vec{x},\vec{\nu})
\end{equation}
agreeing with Eq.~\eqref{eq:RelShown1}. 
\begin{table}
\centering
\setlength{\tabcolsep}{2pt}
\begin{tabular}{@{}c@{}|c|c}
Local configuration
  & $q^{(R)}_{\tfrac{1}{2}\lceil 2x_j \rceil}
   \ket{\vec{x},\vec{\nu}}$
& Identity to show \\[10pt]
\hline\hline
\begin{tabular}{@{}>{\centering\arraybackslash}p{0.5cm}|>{\centering\arraybackslash}p{5.5cm}@{}}
    I &
    \rule[-2ex]{0pt}{5ex}
    $\delta_1 \geq \tfrac{11}{6}$ \\[6pt]
    \hline

    II &
    \rule[-2ex]{0pt}{8ex}
    $\begin{aligned}
        \nu_j &\neq \nu_{j+1} \\
        \delta_1 &\in
            \{\tfrac{5}{6},\tfrac{7}{6},\tfrac{3}{2}\} \\
        \delta_2 &\geq \tfrac{4}{3}
    \end{aligned}$ \\[20pt]
    \hline

    III &
    \rule[-2ex]{0pt}{6ex}
    $\begin{aligned}
        (\nu_j,\nu_{j+1},\nu_{j+2})
            &= (\nu,-\nu,-\nu) \\
        (\delta_1,\delta_2)
            &= (\tfrac{5}{6},\tfrac{4}{3})
    \end{aligned}$ \\[12pt]
\end{tabular}
&
  $\ket{\phi_j^{(R)}(\vec{x},\vec{\nu})}$
&
$\psi_{\sigma}
  (\phi_j^{(R)}(\vec{x},\vec{\nu}))
  = \mathrm{e}^{i k_{\sigma(j)}}
    \psi_{\sigma}(\vec{x},\vec{\nu})$
\\
\hline\hline
\begin{tabular}{@{}>{\centering\arraybackslash}p{0.5cm}|>{\centering\arraybackslash}p{5.5cm}@{}}
    IV &
    $\begin{aligned}
        \nu_j &= \nu_{j+1} \\
        x_{j+1}-x_j &= \tfrac{4}{3}
    \end{aligned}$ \\[12pt]
    \hline

    V &
    \rule[-2ex]{0pt}{8ex}
    $\begin{aligned}
        &(\nu_j,\nu_{j+1},\nu_{j+2}) = (\nu,-\nu,\nu) \\
        &(\delta_1,\delta_2) \in
        \left\{
            \left(\frac{5}{6},\frac{7}{6}\right),
            \left(\frac{7}{6},\frac{5}{6}\right)
        \right\}
    \end{aligned}$
\end{tabular}
&
$0$
&
$\sum\limits_{\sigma}
  \mathrm{e}^{i k_{\sigma(j)}}
  \psi_{\sigma}(\vec{x},\vec{\nu}) = 0$
\end{tabular}

\caption{Local identities used to verify Eqs.~\eqref{eq:RelShown1} and~\eqref{eq:RelShown2}
for any number of particles. Here
$\delta_i = x_{j+i}-x_{j+i-1}$ is the separation between consecutive quasiparticles. The first column lists the five local configurations, the middle column gives the action of $q_s^{(R)}$, and the final column gives the identity to be verified. Cases~I--III follow from Eq.~\eqref{eq:hopCondsR}, while cases~IV and~V correspond to the first two entries of Eq.~\eqref{eq:thetaJExplicit}. Case~III takes priority when the conditions for cases~II and~III overlap.}
\label{tab:proofConds}
\end{table}
\paragraph{Case II.}
Let $(\nu_j,\nu_{j+1}) = (\nu,-\nu)$, $\delta_1 \in \{5/6,7/6,3/2\}$ and $\delta_2 \geq 4/3$. The quasiparticle coordinates update as
\begin{equation}
  \begin{aligned}
    x_j^{\prime} &= x_{j+1} - \frac{2}{3}, &\qquad \nu_j^{\prime} &= -\nu, \\
    x_{j+1}^{\prime} &= x_j + \frac{5}{3}, & \nu_{j+1}^{\prime} &= \nu.
  \end{aligned}
\end{equation}
where the particle with momentum $k_{\sigma(j)}$ has moved to $x_{j+1}^{\prime}$ and the particle with $k_{\sigma(j+1)}$ has moved to $x_{j}^{\prime}$, with displacements in the plane-wave factor of $5/3$ and $-2/3$, respectively. The order of the particles has also swapped, and therefore we have to multiply with an appropriate $S_{\nu-\nu}$ factor,
\begin{equation}
	\frac{\zeta_{\sigma^-,\sigma^+}(\vec{x}^{\prime},\vec{\nu}^{\prime})}{\zeta_{\sigma^-,\sigma^+}(\vec{x},\vec{\nu})} = S_{-\nu\nu}(k_{\sigma(j+1)},k_{\sigma(j)})=\mathrm{e}^{\frac{2i}{3}\left(k_{\sigma(j+1)}-k_{\sigma(j)}\right)}
\end{equation}
where we have implicitly used the relationship that $S_{-+}(k_{\sigma(j+1)},k_{\sigma(j)})=S_{+-}^{-1}(k_{\sigma(j)},k_{\sigma(j+1)})$. Combining this with the change in the plane-wave factor gives us
\begin{equation}
	\psi_{\sigma}(\vec{x}^{\prime},\vec{\nu}^{\prime}) = \mathrm{e}^{\frac{i}{3}(5k_{\sigma(j)}-2k_{\sigma(j+1)})}\mathrm{e}^{\frac{2i}{3}(k_{\sigma(j+1)}-k_{\sigma(j)})}\psi_{\sigma}(\vec{x},\vec{\nu}) = \mathrm{e}^{i k_{\sigma(j)}}\psi_{\sigma}(\vec{x},\vec{\nu}) 
\end{equation}
which again agrees with Eq.~\eqref{eq:RelShown1}.
\paragraph{Case III.}
Let $(\nu_j,\nu_{j+1},\nu_{j+2}) = (\nu,-\nu,-\nu)$ and $(\delta_1,\delta_2) = (5/6,4/3)$. The quasiparticle coordinates in this case update as
\begin{equation}\label{eq:3qpCoordUpdates}
	\begin{aligned}
		x_j^{\prime} &= x_{j+1}-\frac{2}{3}, &\qquad \nu_j^{\prime} &= -\nu,\\
		x_{j+1}^{\prime} &= x_{j+2}-\frac{2}{3}, & \nu_{j+1}^{\prime} &= -\nu,\\ 
		x_{j+2}^{\prime} &= x_j+\frac{7}{3}, & \nu_{j+2}^{\prime} &= \nu.
	\end{aligned}
\end{equation}
The particle initially at $x_j$ passes both neighbours of the opposite species (and these preserve their order); the corresponding displacements of these particles are $7/3,-2/3,-2/3$, respectively. Then, the particle initially at $x_j$ passing the two other particles also picks up opposite species $S$-matrices, given by
\begin{equation}
	\frac{\zeta_{\sigma^-,\sigma^+}(\vec{x}^{\prime},\vec{\nu}^{\prime})}{\zeta_{\sigma^-,\sigma^+}(\vec{x},\vec{\nu})} = \prod\limits_{a=1}^{2} S_{-\nu\nu}(k_{\sigma(j+a)},k_{\sigma(j)}) = \mathrm{e}^{\frac{2i}{3}\left(k_{\sigma(j+1)}+k_{\sigma(j+2)}-2k_{\sigma(j)}\right)}.
\end{equation}
Again, combining this and the terms generated by the displacements of the quasiparticles gives
\begin{equation}
	\begin{aligned}
	\psi_{\sigma}(\vec{x}^{\prime},\vec{\nu}^{\prime})&=\mathrm{e}^{\frac{i}{3}\left(7k_{\sigma(j)}-2k_{\sigma(j+1)}-2k_{\sigma{(j+2)}}\right)}\mathrm{e}^{\frac{2i}{3}\left(k_{\sigma(j+1)}+k_{\sigma(j+2)}-2k_{\sigma(j)}\right)}\psi_{\sigma}(\vec{x},\vec{\nu}) \\
	&=\mathrm{e}^{i k_{\sigma(j)}}\psi_{\sigma}(\vec{x},\vec{\nu}).
	\end{aligned}
\end{equation}
Thus showing that also in for this case and indeed in general that Eq.~\eqref{eq:RelShown1} holds.

\subsection{Blocked terms}\label{app:QProof2}
For cases~IV and V of Table~\ref{tab:proofConds}, we have $\theta_j^{(R)}(\vec{x},\vec{\nu})=0$, and therefore we require that Eq.~\eqref{eq:RelShown2} holds. We do this by dividing all the permutations of momenta into pairs, and show that the sum in Eq.~\eqref{eq:RelShown2} is $0$ also for each pair (and not only for the full sum).

\paragraph{Case IV.}
Let $\nu_j = \nu_{j+1} = \nu$ and $\delta_1=4/3$, and define the paired permutation to $\sigma$, $\tilde{\sigma}$, as
\begin{equation}
	{\tilde{\sigma}(j)} = {\sigma(j+1)}, \quad {\tilde{\sigma}(j+1)} = {\sigma(j)},
    \quad\text{ and }\quad
  \tilde{\sigma}(l)=\sigma(l),\quad \text{if } l\not\in\{j,j+1\}.
\end{equation}
Since both particles are of the same species, there is no change in $\zeta_{\sigma}$ and only $\xi_{\sigma^{\nu}}^{\nu}$ changes while $\xi_{\sigma^{-\nu}}^{-\nu}$ remains fixed. In particular, the ratio of these factors before and after gives
\begin{equation}
	\frac{\xi_{\tilde{\sigma}}}{\xi_{\sigma}} = -S_{\nu\nu}(k_{\sigma(j+1)},k_{\sigma(j)}) = -\mathrm{e}^{\frac{i}{3}\left(k_{\sigma(j+1)}-k_{\sigma(j)}\right)}.
\end{equation}
Then combining this and using the fact that $\delta_1 = x_{j+1}-x_j = 4/3$, we have
\begin{equation}\label{eq:caseIV1}
	\begin{aligned}
		\frac{\psi_{\tilde{\sigma}}(\vec{x},\vec{\nu})}{\psi_{\sigma}(\vec{x},\vec{\nu})} = -\mathrm{e}^{i(k_{\sigma(j)}-k_{\sigma(j+1)})(x_{j+1}-x_j)}\mathrm{e}^{\frac{i}{3}\left(k_{\sigma(j+1)}-k_{\sigma(j)}\right)} =-\mathrm{e}^{i\left(k_{\sigma(j)}-k_{\sigma(j+1)}\right)}.
	\end{aligned}
\end{equation}
We can then divide the sum over permutations into pairs
\begin{equation}\label{eq:permsCancel}
  \sum_{\sigma}
  \mathrm{e}^{ik_{\sigma(j)}}\psi_{\sigma}(\vec{x},\vec{\nu})
  =\frac{1}{2}\sum_{\sigma} \left[
    \mathrm{e}^{ik_{\sigma(j)}}
    \psi_{\sigma}(\vec{x},\vec{\nu})+\mathrm{e}^{ik_{\sigma(j+1)}}\psi_{\tilde{\sigma}}(\vec{x},\vec{\nu})\right]=0,
\end{equation}
where we used Eq.~\eqref{eq:caseIV1} in the last equality, thus verifying Eq.~\eqref{eq:RelShown2} for this case.

\paragraph{Case V.}
Let $(\nu_j,\nu_{j+1},\nu_{j+2}) = (\nu,-\nu,\nu)$ with the gaps between quasiparticles as $(5/6,7/6)$ or $(7/6,5/6)$. In either case, the separation between the outer two particles is $x_{j+2}-x_j =2$. We pair the permutations of the outer two particles of species $\nu$ as 
\begin{equation}
	{\tilde{\sigma}(j)} = {\sigma(j+2)}, \qquad {\tilde{\sigma}(j+2)} = {\sigma(j)},
    \quad\text{otherwise }
	{\tilde{\sigma}(l)} = {\sigma(l)}.
\end{equation}
Like before, this reverses the order of the same species particles giving
\begin{equation}
	\frac{\xi_{\tilde{\sigma}}}{\xi_{\sigma}} = -S_{\nu\nu}(k_{\sigma(j+2)},k_{\sigma(j)}) = -\mathrm{e}^{\frac{i}{3}\left(k_{\sigma(j+2)}-k_{\sigma(j)}\right)}.
\end{equation}
In this case, however, the relative ordering of opposite species quasiparticles has changed, giving us a non-trivial factor of 
\begin{equation}
	\frac{\zeta_{\tilde{\sigma}}(\vec{x},\vec{\nu})}{\zeta_{\sigma}(\vec{x},\vec{\nu})} = \begin{cases}
		\dfrac{S_{+-}(k_{\sigma(j+2)},k_{\sigma(j+1)})}{S_{+-}(k_{\sigma(j)},k_{\sigma(j+1)})}, \quad &\nu = +, \\
		\dfrac{S_{+-}(k_{\sigma(j+1)},k_{\sigma(j)})}{S_{+-}(k_{\sigma(j+1)},k_{\sigma(j+2)})}, \quad &\nu = -.
	\end{cases}
\end{equation}
In either case, this gives
\begin{equation}
	\frac{\zeta_{\tilde{\sigma}}(\vec{x},\vec{\nu})}{\zeta_{\sigma}(\vec{x},\vec{\nu})} =\mathrm{e}^{\frac{2i}{3}\left(k_{\sigma(j+2)}-k_{\sigma(j)}\right)}.
\end{equation}
Then, combining everything and using the fact that the separation of the outer two particles is $2$, we have
\begin{equation}
\begin{aligned}
\frac{\psi_{\tilde{\sigma}}(\vec{x},\vec{\nu})}{\psi_{\sigma}(\vec{x},\vec{\nu})}=-\mathrm{e}^{i\left(\frac{1}{3}+\frac{2}{3}-2\right)\left(k_{\sigma(j+2)}-k_{\sigma(j)}\right)}=-\mathrm{e}^{i\left(k_{\sigma(j)}-k_{\sigma(j+2)}\right)}.
\end{aligned}
\end{equation}
This is equivalent to Eq.~\eqref{eq:caseIV1}, so we obtain the same cancellation as in Eq.~\eqref{eq:permsCancel}. Thus, we have shown that Eq.~\eqref{eq:RelShown2} holds in all cases.
\subsection{Operator \texorpdfstring{$Q^{(R)}$}{Q R}} \label{app:QReigenvalue}
Instead of repeating an analogous procedure to that of Section~\ref{sec:betheNqp}, we can get the eigenvalue of $Q^{(R)}$ through a symmetry argument. Let $R$ be the reflection operator
\begin{equation}
R\ket{s_0s_{1/2}\ldots s_{L-1} s_{L-1/2}} = \ket{s_{L-1/2} s_{L-1} \ldots s_{1/2}s_0},
\end{equation}
which transforms between $Q^{(L)}$ and $Q^{(R)}$
\begin{equation}
  R Q^{(R)} R = Q^{(L)},
\end{equation}
and acts on quasiparticle coordinates as $x_j \rightarrow L-1/3-x_j$ so that 
\begin{equation}
  R \ket{\Psi(\vec{k})} = \gamma(\vec{k}) \ket{\Psi(-\vec{k})},\qquad
  \gamma(\vec{k})\in\mathbb{C},\quad \gamma(-\vec{k})=\frac{1}{\gamma(\vec{k})}.
\end{equation}
  Then it follows that
\begin{equation}\label{eq:fullQReigEqn}
  Q^{(R)} \ket{\Psi(\vec{k})} 
  = RQ^{(L)}R\ket{\Psi(\vec{k})} 
  = \Lambda^{(L)}(-\vec{k}) \ket{\Psi(\vec{k})},
\end{equation}
and so we have shown that $\ket{\Psi(\vec{k})}$ is also an eigenvector of $Q^{(R)}$ with the eigenvalue
\begin{equation}
  \Lambda^{(R)}(\vec{k})=\Lambda^{(L)}(-\vec{k}).
\end{equation}

\section{Eigenvalue equation for \texorpdfstring{$U$}{U}}\label{app:UProof}
In the main text, we verify that Eq.~\eqref{eq:genericAnsatz1} is an eigenstate of the bare evolution operator $U$ in the cases where particles are well-separated (cf. Eq.~\eqref{eq:wellSepU}). It remains to show that this holds in the cases where particles are close to interaction, in particular when Eq.~\eqref{eq:Ucollision} applies. To do this, we follow a similar procedure to App.~\ref{app:explicitQproof}, in particular by considering the local evolution of interacting quasiparticles and showing that this generates the appropriate phase factor. 

An interaction occurs when $(\nu_j,\nu_{j+1})=(+,-)$ and $x_{j+1}-x_j \in \{\tfrac{5}{6},\tfrac{7}{6}\}$. For either separation, evolution under $U$ gives 
\begin{equation}
  \begin{aligned}
    x_j^{\prime}&=x_{j+1}-1, &\qquad \nu_j^{\prime}&=-,\\
    x_{j+1}^{\prime}&=x_j+1, &\qquad \nu_{j+1}^{\prime} &= +,
  \end{aligned}
\end{equation}
where the particles have exchanged their relative ordering, and primes ($\prime$) denote the positions/types after the time-evolution step. Then, for fixed $\sigma$ and letting $r$ and $l$ denote the position of the right and left- moving quasiparticles within their species, respectively, the right-moving quasiparticle update as $x_{j} \rightarrow x_{j}+1$ while the left-moving quasiparticle updates as $x_{j+1} \rightarrow x_{j+1}-1$. The ordering within each species is preserved so both factors of $\xi_{\sigma^{\nu}}^{(\nu)}$ are unchanged, while the swapping of the order of the opposite species quasiparticles removes a factor of $S_{+-}(k^+_{\sigma^+(r)},k^-_{\sigma^-(l)})$ from $\zeta_{\sigma}$. Then, considering the ratio of the amplitude before and after updating gives 
\begin{equation}
	\begin{aligned}
	\mathrm{e}^{i(k_{\sigma(j)}-k_{\sigma(j+1)})}S_{+-}^{-1}(k_{\sigma(j)},k_{\sigma(j+1)})=
	\mathrm{e}^{\frac{i}{3}(k_{\sigma(j)}-k_{\sigma(j+1)})},
	\end{aligned}
\end{equation}
which is precisely the product of the phases that would be obtained if these particles were well-separated.

Since each interaction involves only a neighbouring $(+,-)$ pair, these are disjoint, and therefore we can multiply the individual contributions from above and the factor $\exp\left(\tfrac{i\nu}{3}k_{\sigma^{\nu}(j)}^{\nu}\right)$ which comes from well-separated particles. Each momentum appears exactly once, so the resulting phase is independent of permutations. Thus,
\begin{equation}\label{eq:UeigValEqnRev}
	\Psi(\vec{x}^{\prime},\vec{\nu}^{\prime})=\exp\left[\frac{i}{3}\sum_{\nu = \pm}\nu \sum_{r=1}^{N^{\nu}}k_r^{\nu}\right]\Psi(\vec{x},\vec{\nu}).
\end{equation}
As each configuration has a unique pre-image, $\bra{\vec{x}^{\prime},\vec{\nu}^{\prime}}U\ket{\Psi} = \Psi(\vec{x},\vec{\nu})$, and so it immediately follows that Eq.~\eqref{eq:wellSepU} holds true generically.
\section{Thermodynamics}\label{app:TBAcalculation}
Here we provide explicit details on the calculation in Section~\ref{sec:TBA}. We start with Eq.~\eqref{eq:GibbsDensity} 
and  wish to minimise this with respect to the densities and subject to Eq.~\eqref{eq:densityAsKernelnew}.
To do this, we perform the variations
\begin{equation}
	\begin{aligned}
		&\rho^{\nu}(k)\to\rho^{\nu}(k) + \delta \rho^{\nu}(k), \\
		&\rho_{\rm{h}}^{\nu}(k)\to\rho_{\rm{h}}^{\nu}(k) + \delta \rho_{\rm{h}}^{\nu}(k).
	\end{aligned}
\end{equation}
This gives us
\begin{equation}\label{eq:gVariationBefore}
  \delta g = -\sum_{\nu = \pm} \int\limits_{-\pi}^{\pi} dk \left\{\mu^{\nu}\delta\rho^{\nu}(k)+\left[\delta\rho^{\nu}(k)\log{\frac{\rho^{\nu}_{\rm{t}}(k)}{\rho^{\nu}(k)}}+\delta\rho^{\nu}_{\rm{h}}(k)\log{\frac{\rho^{\nu}_{\rm{t}}(k)}{\rho^{\nu}_{\rm{h}}(k)}}\right]\right\},
\end{equation}
which must be zero at the minimum. The variations of the densities are not independent; from Eq.~\eqref{eq:densityAsKernelnew} we can express $\delta\rho_{\rm{h}}^{\nu}(k)$ in terms of $\delta\rho^{\nu}(k)$
\begin{equation}
\delta \rho^{\nu}_{\rm{h}}(k) = -\delta \rho^{\nu}(k)-\frac{\delta n^{\nu}}{6 \pi} - \frac{\delta n^{-\nu}}{3\pi}, \quad \delta n^{\nu}=\int\limits_{-\pi}^{\pi} dk \, \delta \rho^{\nu}(k).
\end{equation}
Through standard manipulations, one obtains the expression for this variation as
\begin{equation}
  \mkern-8mu
  \delta g \! =\! -\sum_{\nu=\pm} \int\limits_{-\pi}^{\pi} \!dk \delta\rho^{\nu}(k)\left[\mu^{\nu}+ \log\frac{\rho_{\rm{h}}^{\nu}(k)}{\rho^{\nu}(k)}- \frac{1}{3}\int\limits_{-\pi}^{\pi}\frac{dq}{2\pi}\log\frac{\rho_{\rm{t}}^{\nu}(q)}{\rho_{\rm{h}}^{\nu}(q)}-\frac{2}{3}\int\limits_{-\pi}^{\pi}\frac{dq}{2\pi}\log\frac{\rho_{\rm{t}}^{-\nu}(q)}{\rho_{\rm{h}}^{-\nu}(q)}\right].
  \mkern-8mu
\end{equation}
This equation must hold for any arbitrary variation $\delta \rho^{\nu}(k)$, therefore the expression inside the square braces must be zero. Upon introducing $\eta^{\nu}(k)=\rho^{\nu}_{\rm{h}}(k)/\rho^{\nu}(k)$ as in the main text, we have
\begin{equation}
    \log{\eta^{\nu}(k)}= -\mu^{\nu}+ \frac{1}{3}\int\limits_{-\pi}^{\pi}\frac{dq}{2\pi}\log\left(1+(\eta^{\nu})^{-1}(q)\right)+\frac{2}{3}\int\limits_{-\pi}^{\pi}\frac{dq}{2\pi} \log\left(1+(\eta^{-\nu})^{-1}(q)\right),
\end{equation}
which is equivalent to Eq.~\eqref{eq:TBAequations}.
\end{appendix}

\bibliography{bibliography}

\begin{thebibliography}{10}
\providecommand{\url}[1]{\texttt{#1}}
\providecommand{\urlprefix}{URL }
\expandafter\ifx\csname urlstyle\endcsname\relax
  \providecommand{\doi}[1]{doi:\discretionary{}{}{}#1}\else
  \providecommand{\doi}{doi:\discretionary{}{}{}\begingroup
  \urlstyle{rm}\Url}\fi
\providecommand{\eprint}[2][]{\url{#2}}

\bibitem{bonnes2014lightcone}
L.~Bonnes, F.~H.~L. Essler and A.~M. L{\"a}uchli,
\newblock \emph{``{L}ight-cone'' dynamics after quantum quenches in spin
  chains},
\newblock Phys. Rev. Lett. \textbf{113}, 187203 (2014),
\newblock \doi{10.1103/PhysRevLett.113.187203}.

\bibitem{spohn2018interacting}
H.~Spohn,
\newblock \emph{Interacting and noninteracting integrable systems},
\newblock J. Math. Phys. \textbf{59}(9), 091402 (2018),
\newblock \doi{10.1063/1.5018624}.

\bibitem{lieb1961two}
E.~Lieb, T.~Schultz and D.~Mattis,
\newblock \emph{Two soluble models of an antiferromagnetic chain},
\newblock Ann. Phys. \textbf{16}(3), 407 (1961),
\newblock \doi{10.1016/0003-4916(61)90115-4}.

\bibitem{surace2022fermionic}
J.~Surace and L.~Tagliacozzo,
\newblock \emph{Fermionic {G}aussian states: an introduction to numerical
  approaches},
\newblock SciPost Phys. Lect. Notes p.~54 (2022),
\newblock \doi{10.21468/SciPostPhysLectNotes.54}.

\bibitem{bethe1931theorie}
H.~Bethe,
\newblock \emph{{Zur Theorie der Metalle: I. Eigenwerte und Eigenfunktionen der
  linearen Atomkette}},
\newblock Z. Physik \textbf{71}(3), 205 (1931),
\newblock \doi{10.1007/BF01341708}.

\bibitem{faddeev1996algebraic}
L.~D. Faddeev,
\newblock \emph{How algebraic {B}ethe ansatz works for integrable model},
\newblock \href{https://arxiv.org/abs/hep-th/9605187}{arXiv:hep-th/9605187}
  (1996).

\bibitem{takahashi1999thermodynamics}
M.~Takahashi,
\newblock \emph{Thermodynamics of one-dimensional solvable models},
\newblock Cambridge University Press,
\newblock ISBN 9780511524332,
\newblock \doi{10.1017/CBO9780511524332} (1999).

\bibitem{fendley2019free}
P.~Fendley,
\newblock \emph{Free fermions in disguise},
\newblock J. Phys. A: Math. Theor. \textbf{52}(33), 335002 (2019),
\newblock \doi{10.1088/1751-8121/ab305d}.

\bibitem{alcaraz2020integrable}
F.~C. Alcaraz and R.~A. Pimenta,
\newblock \emph{Integrable quantum spin chains with free fermionic and
  parafermionic spectrum},
\newblock Phys. Rev. B \textbf{102}, 235170 (2020),
\newblock \doi{10.1103/PhysRevB.102.235170}.

\bibitem{fendley2024free}
P.~Fendley and B.~Pozsgay,
\newblock \emph{Free fermions beyond {J}ordan and {W}igner},
\newblock SciPost Phys. \textbf{16}, 102 (2024),
\newblock \doi{10.21468/SciPostPhys.16.4.102}.

\bibitem{vona2025exact}
I.~Vona, M.~Mesty{\'a}n and B.~Pozsgay,
\newblock \emph{Exact real-time dynamics with free fermions in disguise},
\newblock Phys. Rev. B \textbf{111}, 144306 (2025),
\newblock \doi{10.1103/PhysRevB.111.144306}.

\bibitem{fukai2025quantum}
K.~Fukai and B.~Pozsgay,
\newblock \emph{Quantum circuits with free fermions in disguise},
\newblock J. Phys. A: Math. Theor. \textbf{58}(17), 175202 (2025),
\newblock \doi{10.1088/1751-8121/adcd18}.

\bibitem{vernier2026hilbert}
E.~Vernier and L.~Piroli,
\newblock \emph{The {H}ilbert-space structure of free fermions in disguise},
\newblock J. Stat. Mech. \textbf{2026}(1), 013101 (2026),
\newblock \doi{10.1088/1742-5468/ae29f5}.

\bibitem{szaszschagrin2026construction}
D.~Sz{\'a}sz-Schagrin, D.~Cristani, L.~Piroli and E.~Vernier,
\newblock \emph{Construction and simulability of quantum circuits with free
  fermions in disguise},
\newblock Quantum Sci. Technol. \textbf{11}(1), 015044 (2026),
\newblock \doi{10.1088/2058-9565/ae390d}.

\bibitem{szaszschagrin2026correlation}
D.~Szász-Schagrin, P.~Bayona-Pena, L.~Piroli and E.~Vernier,
\newblock \emph{Correlation and entanglement dynamics of free fermions in
  disguise},
\newblock \href{https://arxiv.org/abs/2607.02359}{arXiv:2607.02359} (2026).

\bibitem{zheng2026exact}
M.~Zheng, B.~Pozsgay and S.~Chen,
\newblock \emph{Exact solutions of hidden free fermion models},
\newblock \href{https://arxiv.org/abs/2609.14134}{arXiv:2609.14134} (2026).

\bibitem{denardis2014analytical}
J.~De~Nardis and J.-S. Caux,
\newblock \emph{Analytical expression for a post-quench time evolution of the
  one-body density matrix of one-dimensional hard-core bosons},
\newblock J. Stat. Mech. \textbf{2014}(12), P12012 (2014),
\newblock \doi{10.1088/1742-5468/2014/12/P12012}.

\bibitem{pozsgay2014quantum}
B.~Pozsgay,
\newblock \emph{Quantum quenches and generalized {G}ibbs ensemble in a {B}ethe
  ansatz solvable lattice model of interacting bosons},
\newblock J. Stat. Mech. \textbf{2014}(10), P10045 (2014),
\newblock \doi{10.1088/1742-5468/2014/10/P10045}.

\bibitem{pozsgay2016real}
B.~Pozsgay and V.~Eisler,
\newblock \emph{Real-time dynamics in a strongly interacting bosonic hopping
  model: global quenches and mapping to the {XX} chain},
\newblock J. Stat. Mech. \textbf{2016}(5), 053107 (2016),
\newblock \doi{10.1088/1742-5468/2016/05/053107}.

\bibitem{piroli2017exact}
L.~Piroli and P.~Calabrese,
\newblock \emph{Exact dynamics following an interaction quench in a
  one-dimensional anyonic gas},
\newblock Phys. Rev. A \textbf{96}, 023611 (2017),
\newblock \doi{10.1103/PhysRevA.96.023611}.

\bibitem{bertini2017quantum}
B.~Bertini, E.~Tartaglia and P.~Calabrese,
\newblock \emph{{Quantum quench in the infinitely repulsive Hubbard model: the
  stationary state}},
\newblock J. Stat. Mech. \textbf{2017}(10), 103107 (2017),
\newblock \doi{10.1088/1742-5468/aa8c2c}.

\bibitem{yang2020hilbert}
Z.-C. Yang, F.~Liu, A.~V. Gorshkov and T.~Iadecola,
\newblock \emph{Hilbert-space fragmentation from strict confinement},
\newblock Phys. Rev. Lett. \textbf{124}, 207602 (2020),
\newblock \doi{10.1103/PhysRevLett.124.207602}.

\bibitem{zadnik2021folded1}
L.~Zadnik and M.~Fagotti,
\newblock \emph{{T}he {F}olded {S}pin-1/2 {XXZ} {M}odel: {I.}
  {D}iagonalisation, {J}amming, and {G}round {S}tate {P}roperties},
\newblock SciPost Phys. Core \textbf{4}, 010 (2021),
\newblock \doi{10.21468/SciPostPhysCore.4.2.010}.

\bibitem{zadnik2021folded2}
L.~Zadnik, K.~Bidzhiev and M.~Fagotti,
\newblock \emph{The folded spin-1/2 {XXZ} model: {II.} {T}hermodynamics and
  hydrodynamics with a minimal set of charges},
\newblock SciPost Phys. \textbf{10}, 099 (2021),
\newblock \doi{10.21468/SciPostPhys.10.5.099}.

\bibitem{pozsgay2021integrable}
B.~Pozsgay, T.~Gombor, A.~Hutsalyuk, Y.~Jiang, L.~Pristy{\'a}k and E.~Vernier,
\newblock \emph{Integrable spin chain with {H}ilbert space fragmentation and
  solvable real-time dynamics},
\newblock Phys. Rev. E \textbf{104}, 044106 (2021),
\newblock \doi{10.1103/PhysRevE.104.044106}.

\bibitem{tartaglia2022realtime}
E.~Tartaglia, P.~Calabrese and B.~Bertini,
\newblock \emph{Real-time evolution in the {H}ubbard model with infinite
  repulsion},
\newblock SciPost Phys. \textbf{12}, 028 (2022),
\newblock \doi{10.21468/SciPostPhys.12.1.028}.

\bibitem{medenjak2017diffusion}
M.~Medenjak, K.~Klobas and T.~Prosen,
\newblock \emph{Diffusion in deterministic interacting lattice systems},
\newblock Phys. Rev. Lett. \textbf{119}, 110603 (2017),
\newblock \doi{10.1103/PhysRevLett.119.110603}.

\bibitem{medenjak2019twospecies}
M.~Medenjak, V.~Popkov, T.~Prosen, E.~Ragoucy and M.~Vanicat,
\newblock \emph{Two-species hardcore reversible cellular automaton: matrix
  ansatz for dynamics and nonequilibrium stationary state},
\newblock SciPost Phys. \textbf{6}, 074 (2019),
\newblock \doi{10.21468/SciPostPhys.6.6.074}.

\bibitem{friedman2019integrable}
A.~J. Friedman, S.~Gopalakrishnan and R.~Vasseur,
\newblock \emph{Integrable many-body quantum {F}loquet-{T}houless pumps},
\newblock Phys. Rev. Lett. \textbf{123}, 170603 (2019),
\newblock \doi{10.1103/PhysRevLett.123.170603}.

\bibitem{buca2021rule}
B.~Bu{\v{c}}a, K.~Klobas and T.~Prosen,
\newblock \emph{Rule 54: Exactly solvable model of nonequilibrium statistical
  mechanics},
\newblock J. Stat. Mech. \textbf{2021}(7), 074001 (2021),
\newblock \doi{10.1088/1742-5468/ac096b}.

\bibitem{klobas2021exact}
K.~Klobas, B.~Bertini and L.~Piroli,
\newblock \emph{Exact thermalization dynamics in the ``{R}ule 54'' quantum
  cellular automaton},
\newblock Phys. Rev. Lett. \textbf{126}(16), 160602 (2021),
\newblock \doi{10.1103/PhysRevLett.126.160602}.

\bibitem{gombor2022superintegrable}
T.~Gombor and B.~Pozsgay,
\newblock \emph{Superintegrable cellular automata and dual unitary gates from
  {Y}ang-{B}axter maps},
\newblock SciPost Phys. \textbf{12}, 102 (2022),
\newblock \doi{10.21468/SciPostPhys.12.3.102}.

\bibitem{gombor2024integrable}
T.~Gombor and B.~Pozsgay,
\newblock \emph{Integrable deformations of superintegrable quantum circuits},
\newblock SciPost Phys. \textbf{16}, 114 (2024),
\newblock \doi{10.21468/SciPostPhys.16.4.114}.

\bibitem{krajnik2022exact}
{\v{Z}}.~Krajnik, J.~Schmidt, V.~Pasquier, E.~Ilievski and T.~Prosen,
\newblock \emph{Exact anomalous current fluctuations in a deterministic
  interacting model},
\newblock Phys. Rev. Lett. \textbf{128}, 160601 (2022),
\newblock \doi{10.1103/PhysRevLett.128.160601}.

\bibitem{wilkinson2020exact}
J.~W.~P. Wilkinson, K.~Klobas, T.~Prosen and J.~P. Garrahan,
\newblock \emph{Exact solution of the {F}loquet-{PXP} cellular automaton},
\newblock Phys. Rev. E \textbf{102}(6), 062107 (2020),
\newblock \doi{10.1103/PhysRevE.102.062107}.

\bibitem{iadecola2020nonergodic}
T.~Iadecola and S.~Vijay,
\newblock \emph{Nonergodic quantum dynamics from deformations of classical
  cellular automata},
\newblock Phys. Rev. B \textbf{102}, 180302(R) (2020),
\newblock \doi{10.1103/PhysRevB.102.180302}.

\bibitem{giudici2024unravelling}
G.~Giudici, F.~M. Surace and H.~Pichler,
\newblock \emph{Unraveling {PXP} {M}any-{B}ody {S}cars through {F}loquet
  {D}ynamics},
\newblock Phys. Rev. Lett. \textbf{133}, 190404 (2024),
\newblock \doi{10.1103/PhysRevLett.133.190404}.

\bibitem{white2026quantum}
R.~White, V.~Ramesh, A.~Impertro, S.~Anand, F.~Cesa, G.~Giudici, T.~Iadecola,
  H.~Pichler and H.~Bernien,
\newblock \emph{{Q}uantum {C}ellular {A}utomata on a {D}ual-{S}pecies {R}ydberg
  {P}rocessor},
\newblock \href{https://arxiv.org/abs/2601.16257}{arXiv:2601.16257} (2026).

\bibitem{cesa2026engineering}
F.~Cesa, A.~Di~Fini, D.~A. Korbany, R.~Tricarico, H.~Bernien, H.~Pichler and
  L.~Piroli,
\newblock \emph{Engineering discrete local dynamics in globally driven
  dual-species atom arrays},
\newblock PRX Quantum \textbf{7}, 043036 (2026),
\newblock \doi{10.1103/r726-r5xr}.

\bibitem{sachdev2002mott}
S.~Sachdev, K.~Sengupta and S.~M. Girvin,
\newblock \emph{Mott insulators in strong electric fields},
\newblock Phys. Rev. B \textbf{66}, 075128 (2002),
\newblock \doi{10.1103/PhysRevB.66.075128}.

\bibitem{fendley2004competing}
P.~Fendley, K.~Sengupta and S.~Sachdev,
\newblock \emph{Competing density-wave orders in a one-dimensional hard-boson
  model},
\newblock Phys. Rev. B \textbf{69}, 075106 (2004),
\newblock \doi{10.1103/PhysRevB.69.075106}.

\bibitem{lesanovsky2011many}
I.~Lesanovsky,
\newblock \emph{Many-body spin interactions and the ground state of a dense
  {R}ydberg lattice gas},
\newblock Phys. Rev. Lett. \textbf{106}(2), 025301 (2011),
\newblock \doi{10.1103/PhysRevLett.106.025301}.

\bibitem{bernien2017probing}
H.~Bernien, S.~Schwartz, A.~Keesling, H.~Levine, A.~Omran, H.~Pichler, S.~Choi,
  A.~S. Zibrov, M.~Endres, M.~Greiner \emph{et~al.},
\newblock \emph{Probing many-body dynamics on a 51-atom quantum simulator},
\newblock Nature \textbf{551}(7682), 579 (2017),
\newblock \doi{10.1038/nature24622}.

\bibitem{turner2018weak}
C.~J. Turner, A.~A. Michailidis, D.~A. Abanin, M.~Serbyn and Z.~Papi{\'c},
\newblock \emph{Weak ergodicity breaking from quantum many-body scars},
\newblock Nature Physics \textbf{14}(7), 745 (2018),
\newblock \doi{10.1038/s41567-018-0137-5}.

\bibitem{moudgalya2022quantum}
S.~Moudgalya, B.~A. Bernevig and N.~Regnault,
\newblock \emph{Quantum many-body scars and {H}ilbert space fragmentation: {A}
  review of exact results},
\newblock Rep. Prog. Phys. \textbf{85}(8), 086501 (2022),
\newblock \doi{10.1088/1361-6633/ac73a0}.

\bibitem{klobas2026exact}
K.~Klobas,
\newblock \emph{Exact subsystem dynamics in the deterministic {Floquet-PXP}
  model},
\newblock \href{https://arxiv.org/abs/2606.27337}{arXiv:2607.27337} (2026).

\bibitem{bertini2016transport}
B.~Bertini, M.~Collura, J.~De~Nardis and M.~Fagotti,
\newblock \emph{Transport in out-of-equilibrium {XXZ} chains: Exact profiles of
  charges and currents},
\newblock Phys. Rev. Lett. \textbf{117}(20), 207201 (2016),
\newblock \doi{10.1103/PhysRevLett.117.207201}.

\bibitem{castroalvaredo2016emergent}
O.~A. Castro-Alvaredo, B.~Doyon and T.~Yoshimura,
\newblock \emph{Emergent hydrodynamics in integrable quantum systems out of
  equilibrium},
\newblock Phys. Rev. X \textbf{6}(4), 041065 (2016),
\newblock \doi{10.1103/PhysRevX.6.041065}.

\bibitem{doyon2020lecture}
B.~Doyon,
\newblock \emph{Lecture notes on generalised hydrodynamics},
\newblock SciPost Phys. Lect. Notes p.~18 (2020),
\newblock \doi{10.21468/SciPostPhysLectNotes.18}.

\bibitem{denardis2022correlation}
J.~De~Nardis, B.~Doyon, M.~Medenjak and M.~Panfil,
\newblock \emph{Correlation functions and transport coefficients in generalised
  hydrodynamics},
\newblock J. Stat. Mech. \textbf{2022}(1), 014002 (2022),
\newblock \doi{10.1088/1742-5468/ac3658}.

\bibitem{krajnik2026theory}
{\v{Z}}.~Krajnik, T.~Yoshimura, A.~Bastianello and E.~Ilievski,
\newblock \emph{Theory of convective diffusion},
\newblock \href{https://arxiv.org/abs/2610.40862}{arXiv:2610.40862} (2026).

\bibitem{yang2026solving}
X.-Y. Yang, H.-R. Wang and Z.~Wang,
\newblock \emph{Solving nonequilibrium dynamics via influence matrix bootstrap:
  {Floquet-PXP} model},
\newblock \href{https://arxiv.org/abs/2606.19430}{arXiv:2606.19430} (2026).

\bibitem{bertini2022growth}
B.~Bertini, K.~Klobas, V.~Alba, G.~Lagnese and P.~Calabrese,
\newblock \emph{Growth of {R}\'enyi entropies in interacting integrable models
  and the breakdown of the quasiparticle picture},
\newblock Phys. Rev. X \textbf{12}, 031016 (2022),
\newblock \doi{10.1103/PhysRevX.12.031016}.

\bibitem{bertini2023nonequilibrium}
B.~Bertini, P.~Calabrese, M.~Collura, K.~Klobas and C.~Rylands,
\newblock \emph{Nonequilibrium full counting statistics and symmetry-resolved
  entanglement from space-time duality},
\newblock Phys. Rev. Lett. \textbf{131}, 140401 (2023),
\newblock \doi{10.1103/PhysRevLett.131.140401}.

\bibitem{bertini2024dynamics}
B.~Bertini, K.~Klobas, M.~Collura, P.~Calabrese and C.~Rylands,
\newblock \emph{Dynamics of charge fluctuations from asymmetric initial
  states},
\newblock Phys. Rev. B \textbf{109}, 184312 (2024),
\newblock \doi{10.1103/PhysRevB.109.184312}.

\bibitem{gombor2021integrable}
T.~Gombor and B.~Pozsgay,
\newblock \emph{Integrable spin chains and cellular automata with medium-range
  interaction},
\newblock Phys. Rev. E \textbf{104}(5), 054123 (2021),
\newblock \doi{10.1103/PhysRevE.104.054123}.

\bibitem{corcoran2025integrable}
L.~Corcoran, M.~de~Leeuw and B.~Pozsgay,
\newblock \emph{Integrable models on {R}ydberg atom chains},
\newblock SciPost Phys. \textbf{18}, 139 (2025),
\newblock \doi{10.21468/SciPostPhys.18.4.139}.

\bibitem{prosen2007chaos}
T.~Prosen,
\newblock \emph{Chaos and complexity of quantum motion},
\newblock J. Phys. A: Math. Theor. \textbf{40}(28), 7881 (2007),
\newblock \doi{10.1088/1751-8113/40/28/S02}.

\end{thebibliography}

\end{document}